\documentclass{article}
\usepackage[dvipsnames]{xcolor}
\usepackage{authblk}
\usepackage{float}
\usepackage{bm}
\usepackage{placeins}
\usepackage{arxiv}
\makeatletter
\renewcommand{\@date}{}

\makeatother
\usepackage{adjustbox}
\usepackage{etoolbox}
\usepackage{amsmath}
\usepackage{bbm}
\usepackage{amsthm}
\newtheorem{definition}{Definition}

\usepackage[utf8]{inputenc}
\usepackage[T1]{fontenc}
\usepackage{hyperref}
\usepackage{url}
\usepackage{booktabs}
\usepackage{amsfonts}
\usepackage{nicefrac}
\usepackage{microtype}
\usepackage{lineno}
\usepackage{lipsum}
\usepackage{subcaption}
\usepackage{verbatim}
\usepackage{amsmath}
\usepackage{amsthm}
\usepackage{mathptmx} 
\usepackage{mathtools}
\usepackage[english]{babel}
\usepackage{hyperref}
\usepackage{mathptmx}

\numberwithin{equation}{section}
\usepackage{amssymb}
\usepackage{comment}
\usepackage[ruled, lined, linesnumbered, commentsnumbered, longend]{algorithm2e}
\usepackage{amsthm}
\usepackage{graphicx}
\usepackage{dsfont}
\usepackage{epstopdf} 
\usepackage[utf8]{inputenc}
\usepackage[english]{babel}
\usepackage{hyperref}
\DeclareMathAlphabet{\mathpzc}{OT1}{pzc}{m}{it}
\usepackage{mathrsfs}
\usepackage{amsbsy}
\usepackage{amssymb} 
\usepackage{algpseudocode}
\usepackage{listings}
\MakeRobust{\Call}
\allowdisplaybreaks
\AtBeginDocument{
\setlength{\abovedisplayskip}{12pt}
\setlength{\belowdisplayskip}{12pt}
\setlength{\abovedisplayshortskip}{12pt}
\setlength{\belowdisplayshortskip}{12pt}
}
\usepackage{authblk}

\title{
A Tensorial Data-Driven Approach for Damage-Induced Anisotropy}

\author[1]{Amirhossein Amiri-Hezaveh}
\author[2]{Aryan Tyagi}
\author[2,3]{Jan N. Fuhg}
\author[1,*]{Adrian Buganza Tepole}

\affil[1]{Department of Mechanical Engineering, Columbia University, New York, NY, USA}
\affil[2]{Department of Aerospace Engineering and Engineering Mechanics, The University of Texas at Austin, TX, USA}
\affil[3]{Oden Institute for Computational Engineering and Sciences, The University of Texas at Austin, TX, USA}
\begin{document}
\raggedbottom
\date{{}}
\maketitle
\begingroup
\renewcommand{\thefootnote}{\fnsymbol{footnote}}
\footnotetext[1]{\texttt{ab6035@columbia.edu}}
\endgroup
\begin{abstract}

A classical approach to account for material degradation is to define  constitutive equations that impose isotropic softening.  However, material softening can be anisotropic and is generally dependent on the loading history. For example, the Mullins effect, a stress-softening phenomenon observed in elastomers and other polymeric materials, can induce loading-history-dependent anisotropy in the material response.  Here, we propose a new data-driven framework to account for this type of response.  Damage is represented by a second-order integrity tensor that acts directly on the strain measures and evolves according to a damage surface and a damage flow potential.  The approach is consistent with the principles of constitutive modeling in continuum mechanics. Specifically, objectivity and polyconvexity are built into the energy representation. The structure of the damage potential, along with a new set of mixed-invariants of the integrity tensor and  thermodynamic force, fulfills the non-negative dissipation rate and the irreversibility conditions by construction. For training, a new decoupled scheme is proposed in which the Helmholtz free energy and latent integrity histories are first learned, followed by decoupled training of the loading function and damage flow potential, and joint fine-tuning at the end. To highlight the features of the method, we  evaluate the model using three synthetic datasets, test the model against multiaxial cyclic experimental data on a double-network hydrogel, and use the model in a mixed finite element analysis of a notched plate coupling with two nonlocal damage fields. 
\end{abstract}
\section{Introduction}
Polymeric materials are widely used in bioengineering \cite{maitz2015applications, socci2023polymeric}, mechanical systems \cite{gehling2023fatigue}, aerospace applications \cite{bhuvaneswari2016elastomers}, and soft robotic devices \cite{zhalmuratova2020reinforced} because of their tunable mechanical response, large deformability, and compatibility with multifunctional design requirements. However, a history-dependent stress-softening phenomenon, known as the Mullins effect, is observed in these materials under cyclic loading and unloading at large deformations \cite{mullins1948effect, mullins1957theoretical, diani2009mullins}. This behavior can be interpreted as damage-induced degradation of the elastic response, where mechanisms such as chain rupture, filler--matrix debonding, and network alteration reduce the material stiffness during subsequent loading cycles \cite{simo1987fully,govindjee1991micro}. Experimental studies further show that Mullins softening depends on the loading mode and direction. For instance, multiaxial cyclic tests demonstrate different responses under uniaxial and equibiaxial loading \cite{palmieri2009mullins}. Directional reloading tests also show stronger softening along the previous loading direction than in transverse directions \cite{machado2012induced, mai2017induced}. These results motivate the development of constitutive frameworks with a tensorial description of damage to account for the induced anisotropy. %Such a description must be incorporated into constitutive models that can represent the nonlinear elastic response and the evolution of internal damage variables in a thermodynamically consistent manner.

In phenomenological continuum damage mechanics, material degradation is represented by internal variables that describe the loss of mechanical resistance due to microstructural changes such as microcrack growth, cavity formation, chain rupture, or bond breakage \cite{ Rabotnov1969, hayhurst1973effect, kachanov1999rupture, ducrot2014toughening}. The simplest representation is a scalar damage variable, which has been widely used to model isotropic stiffness degradation through effective stress concepts, equivalent strain or energy measures, and thermodynamically consistent evolution laws \cite{leckie1978constitutive, lemaitre1984use, Lemaitre1985Continuous, mazars1985application, simo1987strain, ju1989energy, carol1994unified}. Several constitutive frameworks have been proposed to model the Mullins effect through this setting. Pseudo-elastic formulations modify the underlying hyperelastic response through a softening variable related to the maximum strain energy previously attained \cite{ogden1999pseudo, dorfmann2003pseudo}. Damage-based approaches introduce an internal damage variable that evolves with a scalar measure of the maximum load or deformation and directly reduces the stress response \cite{simo1987fully, beatty2000stress, chagnon2004relevance}. Another class of models is based on the concept of strain amplification \cite{mullins1965stress} and attributes softening to changes in local strain amplification in the rubber matrix as filler structures break down or rearrange \cite{kluppel2000generalized,plagge2017physically}. Selected models of idealized isotropic Mullins softening were compared under cyclic uniaxial, pure-shear, and equibiaxial loading in Ref. \cite{ricker2021comparison}. %However, these models rely on scalar history variables and are therefore restrictive when stress softening becomes direction-dependent under multiaxial loading.

However, the isotropic damage models discussed above cannot describe direction-dependent softening. For materials in which loading induces anisotropic softening, tensorial damage variables are more appropriate because they carry both the magnitude and orientation of damage \cite{leckie1981tensorial, sidoroff1981description, cordebois1982damage, cordebois1982anisotropic, Ladeveze1983, chow1987anisotropic, onat1988representation,ju1990isotropic, carol2001formulation}. In particular, second-order damage tensors provide a physically interpretable framework for representing anisotropic degradation through principal damage values and directions \cite{murakami1981continuum, Murakami1988, murakami2012continuum}. Menzel et al. in particular developed a finite-strain model for anisotropic damage using a second-order damage metric associated with a fictitious undamaged configuration \cite{menzel2001theoretical}. The model relies on strain-energy equivalence to define the free energy. This metric-based formulation is attractive for damage-induced anisotropy because the evolving damage tensor enters the invariant structure of the energy, allowing initially isotropic hyperelastic potentials to generate anisotropic stiffness degradation as damage evolves \cite{menzel2001theoretical}. Other anisotropic Mullins models employ microsphere or full-network formulations with directional damage \cite{miehe2005mullins, zhan2023general},
changes in material symmetry \cite{dorfmann2012symmetry}, directional strain amplification \cite{merckel2013anisotropic}, and macroscopic damage tensors governed by damage surfaces and flow rules \cite{kumar2024anisotropic}. These models can reproduce directional softening. \

However, existing analytical  formulations become restrictive when the observed response is highly nonlinear and sensitive to the loading mode. Data-driven constitutive models offer more flexibility by learning constitutive functions directly from the data. Neural networks are one option for representing these functions. Early neural-network constitutive models treated material behavior primarily as a regression problem, learning stress--strain relations directly from data without explicitly enforcing physical constraints \cite{ghaboussi1991knowledge}. More recently, the community has moved towards embedding physical constraints and mechanistic assumptions directly into the neural architectures to enforce them implicitly.  Initially restricted to elastic behavior, this has resulted in the development of Constitutive Artificial Neural Networks (CANNs) \cite{linka2023cann}, rectified polyconvex neural networks \cite{chen2022polyconvex}, polyconvex neural ordinary differential equations (NODEs) \cite{tac2022data}, and physics-augmented neural networks (PANNs) \cite{linden2023neural}, see Ref. \cite{fuhg2024review} for a broader review. 
For dissipative materials, a fundamental physical requirement is the non-negativity of the dissipation rate, as expressed by the Clausius--Duhem inequality \cite{coleman1967thermodynamics}.  In this regard, data-driven approaches that satisfy this inequality by construction have been developed for some classes of dissipative materials.  Based on the idea of generalized standard materials \cite{halphen1975gsm}, physics-augmented neural networks have been developed for nonlinear viscoelasticity at small strains using only stress and strain histories for training \cite{rosenkranz2024viscoelasticity}. A convex neural-network framework has been proposed to learn small-strain elastic, viscoelastic, plastic, and viscoplastic responses, including hardening, while satisfying thermodynamic consistency by construction \cite{flaschel2025gsm}. Related thermodynamically constrained frameworks use limited uniaxial data to learn elastoplastic behavior, including modular learning of small-strain hardening laws and automated discovery of finite-strain models with mixed isotropic and kinematic hardening \cite{fuhg2023modular, jadoon2025automated}. At finite strains, inelastic Constitutive Artificial Neural Networks (iCANNs) use a generalized dual potential to ensure thermodynamic consistency and accommodate pressure-sensitive inelasticity \cite{holthusen2026dual}. Also, potential-based formulations address anisotropic finite-strain inelasticity using mixed invariants of elastic, inelastic, and structural tensors \cite{holthusen2026anisotropic}. A hierarchy of learning frameworks for inelastic material modeling has been discussed in Ref. \cite{Jones2026}.
The literature on using these ideas for modeling damage is relatively sparse. The only works that we are aware of use data-driven approaches that rely on scalar damage variables, particularly for isotropic damage
\cite{zlatic2024recovering, tac2024data}. In our previous work, we developed a data-driven formulation for multidirectional damage at finite strains and demonstrated its ability to capture damage-induced anisotropy for experimental data \cite{amiri2025physics}.

However, as discussed above, damage-induced anisotropy depends on the loading history, and both the magnitude and principal directions of damage may evolve under non-proportional loading. Here, we propose to use a symmetric positive definite second-order integrity tensor as the evolving structural tensor for initially isotropic materials. The Helmholtz free energy is constructed using polyconvex invariant inputs and monotone input-convex neural networks (ICNNs) \cite{amos2017input} to satisfy objectivity and guarantee polyconvexity. A convex loading function and a convex damage flow potential define a non-associative evolution law for the integrity tensor that allows its principal values and directions to change under non-proportional loading. To ensure non-negative dissipation and irreversible integrity evolution, we require the networks representing the damage flow potential to be convex and non-decreasing in the modified force invariants. No such restrictions are required with respect to the integrity invariants. We therefore adopt the concept of input-specific neural networks \cite{jadoon2026input} to enforce these distinct requirements. To train the model, we extend our previous work \cite{amiri2025physics} and follow a staged training procedure. First, the Helmholtz free energy and an auxiliary model that generates the latent integrity histories are learned to reproduce the stress--strain data while selected constitutive conditions are imposed weakly through penalty terms. The latent integrity increments are then used to initialize the loading function and damage flow potential through a teacher-based loss with an explicit linearized update. During decoupled damage training, the same update is used to fit the loading function and damage flow potential to the stress data over the complete training histories, while the free energy remains fixed up to a trainable positive scale factor. All constitutive functions are subsequently trained jointly using this update, followed by fine-tuning with the implicit backward-Euler update solved by the Newton--Raphson method. 

The remainder of the paper is organized as follows. The general form of the Helmholtz free energy and the non-associative evolution law for the integrity tensor, along with the physical and mathematical conditions, are elaborated in Section \ref{damage_F}. Sections \ref{data_driven_framework} and \ref{training_strategy} present the data-driven formulation and training strategy, respectively. Subsequently, in Section \ref{numerical_results}, we consider several numerical examples, including three synthetic examples that illustrate the characteristics of the method, followed by the double-network hydrogel experiments. In Section \ref{sec:nonlocal_fem}, we consider a boundary value problem for a notched plate using a mixed finite element formulation with the trained hydrogel model as the constitutive equation. Finally, Section \ref{conclusion} discusses the features of the new framework based on the theoretical aspects and numerical examples.    

\section{Framework}\label{damage_F}
In this section, we develop the continuum damage framework in accordance with the physical and mathematical requirements for constitutive equations. Throughout the paper, scalars are denoted by italic letters, while tensors of any order are denoted by boldface letters. For second-order tensors ${\bf A}$ and ${\bf B}$, ${\bf A}:{\bf B}=\operatorname{tr}\left({\bf A}^{T}{\bf B}\right)$ denotes their double contraction, and $\|{\bf A}\|_F=\sqrt{{\bf A}:{\bf A}}$ denotes the Frobenius norm of ${\bf A}$. We write $\langle x\rangle_+=\max\left(0,x\right)$ for the positive part of a scalar $x$. The negative spectral part ${\bf Y}_-$ of a symmetric second-order tensor ${\bf Y}$ is obtained by replacing each eigenvalue $\lambda_i$ with $\min\left(\lambda_i,0\right)$ while preserving the corresponding eigenvectors. Moreover, we use the L\"owner order for symmetric second-order tensors \cite{horn2013matrix}. That is, the relations $\mathbf{A}\prec\mathbf{B}$ and $\mathbf{A}\preceq\mathbf{B}$ indicate that $\mathbf{B}-\mathbf{A}$ is positive definite and positive semidefinite, respectively, with $\succ$ and $\succeq$ denoting the reverse relations.

To begin, we assume that a continuum deformable body, denoted by $\mathcal{B}^0$, is deformed to the spatial configuration $\mathcal{B}^t$. The deformation gradient and the right Cauchy--Green deformation tensor are defined as ${\bf{F}} = {\nabla _{\bf{X}}}{\bf{x}}$ and ${\bf{C}} = {{\bf{F}}^T}{\bf{F}}$, respectively, where ${\bf{x}}$ and ${\bf{X}}$ denote the spatial and material coordinates.    To represent directional degradation, we consider a symmetric positive definite  second-order integrity tensor $\mathbf{D}$ as an internal variable. %The energy is therefore formulated in terms of the objective deformation measure $\mathbf{C}=\mathbf{F}^{T}\mathbf{F}$ and the integrity tensor $\mathbf{D}$. 
The virgin material is represented by $\mathbf{D}=\mathbf{I}$, while eigenvalues of $\mathbf{D}$ below unity quantify the loss of integrity along the associated material directions. The admissible integrity states satisfy $\mathbf{0}\prec\mathbf{D}\preceq\mathbf{I}$. It is noted that since $\mathbf{D}$ is tensor valued, its principal directions may evolve during deformation, allowing the resulting damage-induced anisotropy to change orientation and not be constrained to remain coaxial with the deformation. This property is particularly beneficial under mixed loading conditions, where the principal loading directions may evolve during the deformation history and the preferred directions of damage can rotate accordingly.

As is well known, the development of continuum constitutive equations is subject to several physical and mathematical constraints. In this study, particular attention is given to objectivity, thermodynamic consistency, polyconvexity, and the requirement of zero stress in the undeformed configuration for every admissible integrity state. The Helmholtz free energy is also normalized to zero in the undeformed configuration at full integrity.  Since the objective of the present work is to develop a constitutive framework for damage-induced anisotropy, all derivations are carried out at the material point level. The framework in this study is developed for incompressible materials.  As an application, a trained constitutive model is later used in a gradient-enhanced finite element formulation in Section \ref{sec:nonlocal_fem}. 

\subsection{Helmholtz free energy}
First, by assuming isothermal conditions, the Helmholtz free energy is defined as a function of the objective strain measure ${\bf C}$ and the integrity tensor ${\bf D}$
\begin{linenomath*}
\begin{equation}\label{D0}
\begin{aligned}
\psi^e  = \psi^e \left({\bf{C}},{\bf{D}}\right).
\end{aligned}
\end{equation}
\end{linenomath*}

For an isothermal process, combining the first and second laws of thermodynamics gives the localized Clausius--Duhem inequality in the reference configuration
\begin{linenomath*}
\begin{equation}\label{b3}
\begin{aligned}
\frac{1}{2} {\bf S} : {\bf \dot C} - \dot{\psi}^e \ge 0,
\end{aligned}
\end{equation}
\end{linenomath*}
where $\mathbf S$ denotes the second Piola--Kirchhoff stress tensor. Substituting \eqref{D0} into \eqref{b3} and requiring the inequality to hold for every admissible process yields
\begin{linenomath*}
\begin{equation}\label{b5}
\begin{aligned}
&\mathbf S=2\frac{\partial\psi^e}{\partial\mathbf C},\\
&\mathbf y:\dot{\mathbf D}\geqslant 0,
\end{aligned}
\end{equation}
\end{linenomath*}
where $\mathbf y$ is the thermodynamic force conjugate to the integrity tensor $\mathbf D$, given by
\begin{linenomath*}
\begin{equation}\label{b6}
\begin{aligned}
\mathbf y=-\frac{\partial\psi^e}{\partial\mathbf D}.
\end{aligned}
\end{equation}
\end{linenomath*}
Equations \eqref{b5} and \eqref{b6} lead to the following definition of thermodynamic consistency for constitutive equations
\begin{definition}\label{th_consistency}
A constitutive model is thermodynamically consistent if the stress relation in $\eqref{b5}_1$, the dissipation inequality in $\eqref{b5}_2$, and the conjugate-force relation in \eqref{b6} are satisfied.
\end{definition}
To satisfy the thermodynamic consistency requirements of Definition \ref{th_consistency}, we obtain the stress and thermodynamic force from the Helmholtz free energy according to $\eqref{b5}_1$ and \eqref{b6}, respectively. The integrity evolution law developed in Section \ref{damage_evol} also satisfies the dissipation inequality in $\eqref{b5}_2$.

\paragraph{Polyconvexity and convexity in the integrity tensor.} In nonlinear elasticity, quasiconvexity and coercivity are used to establish the existence of energy minimizers under suitable boundary conditions \cite{Morrey1952,ball1976convexity}. Coercivity can be imposed by suitable growth conditions that govern how the strain energy increases as the deformation approaches singular or unbounded states \cite{muller1994new,holzapfel2000nonlinear}. Since the deformations considered here remain within a moderate range, we do not introduce an explicit growth term. To satisfy the quasiconvexity requirement, we impose polyconvexity, a stronger condition that is more straightforward to verify \cite{ball1976convexity,schroder2003invariant}.  In this regard, we follow Ref. \cite{schroder2003invariant} and define
\begin{definition}
A scalar function $W\left( \bf{F} \right)$ is polyconvex if there exists a convex function of minors of deformation gradients, that is,  ${\cal P}:{\mathbb{R}^{19}} \to \mathbb{R}$ such that
\begin{linenomath*}
\begin{equation}\label{b14}
\begin{aligned}
W\left({\bf F}\right)= {\cal P}\left({\bf{F}},{\rm{cof }}\,\,\,{\bf{F}},J\right), \,\,\, J=\det {\bf{F}}.
\end{aligned}
\end{equation}
\end{linenomath*}
\end{definition}
For the damage-dependent formulation considered here, polyconvexity of $\psi^e\left(\mathbf{F},\mathbf{D}\right)$ is imposed with respect to $\mathbf{F}$ for every fixed admissible integrity tensor $\mathbf{D}$. In addition to this convex structure, we assume that the Helmholtz free energy is convex with respect to the integrity tensor $\mathbf{D}$. This assumption  is inspired by the convex-potential structure of generalized standard materials introduced by \cite{halphen1975gsm} and the associated stability format discussed in \cite{maugin1999thermomechanics}.

As can be seen from \eqref{b14}, the polyconvexity is a convexity condition based on minors of the deformation gradient $\bf F$, while \eqref{D0} is in terms of $\bf C$ to fulfill objectivity.  To construct a generic constitutive framework that satisfies objectivity, polyconvexity,  and convexity with respect to $\bf D$, we adopt a sufficient condition. In particular, a sufficient condition to maintain convexity in the compositional form $f_2\left(f_1\left(x\right)\right)$, where $f_1$ and $f_2$ are nonlinear functions, is that $f_1$ is convex with respect to $x$ and $f_2$ is convex and non-decreasing. It is noted that this condition when $f_1$ is linear is reduced to convexity of $f_2$.  In light of this sufficient condition, one strategy is to express the Helmholtz free energy as a composition of a convex, non-decreasing function with a set of invariants of the deformation tensor that are chosen to fulfill \textit{objectivity} and to be convex with respect to the input arguments of \eqref{b14}. 

To define a suitable set of invariant inputs, we first assume that the  Helmholtz free energy is an isotropic scalar function of $\mathbf C$ and $\mathbf D$. This representation allows $\mathbf{D}$ to account for anisotropy in the response.  It is known that any isotropic scalar function of two symmetric second-order tensors can be expressed in terms of the following equivalent basis of ten invariants \cite{smith1971isotropic,menzel2001theoretical}
\begin{linenomath*}
\begin{equation}\label{D1}
\begin{aligned}
&{I_1} = {\rm tr}\left({\bf{D}}\right),\,\,\,{I_2} = {\rm tr}\left({{\bf{D}}^2}\right),\,\,\,{I_3} = {\rm tr}\left({{\bf{D}}^3}\right),\,\,\,
{I_4} = {\rm tr}\left({\bf{C}}\right),\,\,\,{I_5} = {\rm tr}\left({{\bf{C}}^2}\right),\\
&{I_6} = {\rm tr}\left({{\bf{C}}^3}\right),\,\,\,{I_7} = {\rm tr}\left({\bf{CD}}\right),\,\,\,{I_8} = {\rm tr}\left({{\bf{D}}^2}{\bf{C}}\right),\,\,\,{I_9} = {\rm tr}\left({{\bf{C}}^2}{\bf{D}}\right),\,\,\,
{I_{10}} = {\rm tr}\left({\left({\bf{DC}}\right)^2}\right).
\end{aligned}
\end{equation}
\end{linenomath*}
Nevertheless, the complete integrity basis in \eqref{D1} is not used directly since the energy inputs must be polyconvex and suitable for imposing the vanishing conditions discussed earlier. Motivated by the fictitious undamaged theory in Ref. \cite{menzel2001theoretical}, in this study, we use the following mixed-invariant inputs for the Helmholtz free energy
\begin{linenomath*}
\begin{equation}\label{D7}
\begin{aligned}
I_1^\psi&=\mathrm{tr}\left(\left({\bf C}-{\bf I}\right){\bf D}\right),
&I_2^\psi&=\mathrm{tr}\left(\left({\bf C}^{-1}-{\bf I}\right){\bf D}\right),\\
I_3^\psi&=\mathrm{tr}\left(\left({\bf C}{\bf D}\right)^2\right),
&I_4^\psi&=\mathrm{tr}\left(\left({\bf C}^{-1}{\bf D}\right)^2\right),\\
I_5^\psi&=\mathrm{tr}\left(\left({\bf C}{\bf D}\right)^3\right),
&I_6^\psi&=\mathrm{tr}\left(\left({\bf C}^{-1}{\bf D}\right)^3\right).
\end{aligned}
\end{equation}
\end{linenomath*}
The first-order pair is shifted so that both inputs vanish at ${\bf C}={\bf I}$, which facilitates normalization of the thermodynamic force  while providing a more flexible formulation, as will be explained in the sequel.

It is noted, for a positive definite ${\bf D}$, all six inputs are convex with respect to ${\bf D}$. Furthermore, the inputs involving ${\bf C}$ are polyconvex with respect to ${\bf F}$, while those involving ${\bf C}^{-1}$ are polyconvex under the incompressibility constraint through ${\mathrm{cof}\,\,\,\bf F}$. These properties are shown in Appendix \ref{app:convexity_proofs}. It is also worth mentioning that the linear, quadratic, and cubic invariants preserve the complete spectral information of the mixed tensors ${\bf CD}$ and ${\bf C}^{-1}{\bf D}$ in three dimensions, since higher power traces are dependent through the Cayley--Hamilton theorem.

% As explained in the sequel, in this study, we use $\operatorname{tr}\!\left(\left(\mathbf{C}\mathbf{D}\right)^n\right),\,\,\,
% \operatorname{tr}\!\left(\left(\mathbf{C}^{-1}\mathbf{D}\right)^n\right),\,\,\, n=1,2,3$, which are shown to be polyconvex and convex with resepct to positive definite integrity tensor $\bf D$ (see appendix \ref{app:convexity_proofs} ). These families of invariants characterize the spectral information of the mixed tensors $\mathbf{C} \mathbf{D}$ and $\mathbf{C}^{-1} \mathbf{D}$. 

\paragraph{Normalization conditions.} We require the Helmholtz free energy and the thermodynamic force conjugate to the integrity tensor to vanish in the undeformed configuration at full integrity, i.e., $\mathbf{C}=\mathbf{D}=\mathbf{I}$. The material is also required to be stress-free at $\mathbf{C}=\mathbf{I}$ for every admissible $\mathbf{D}$. These requirements can be written collectively as
\begin{linenomath*}
\begin{equation}\label{b15-2}
\begin{aligned}
&\psi^e\left({\mathbf{I}},{\mathbf{I}}\right) = 0,\\
&{\bf{S}}\left({\mathbf{I}},{\mathbf{D}}\right) = 2{\left. {\frac{{\partial {{ \psi }^e}\left({\mathbf{C}},{\mathbf{D}}\right)}}{{\partial {\bf{C}}}}} \right|_{{\bf{C}} = {\bf{I}}}} = {\bf{0}}, \,\,\, \text{for every admissible } {\mathbf{D}},\\
&{\bf y}\left({\mathbf I},{\mathbf I}\right) = -{\left. {\frac{{\partial {{ \psi }^e}\left({\mathbf{C}},{\mathbf{D}}\right)}}{{\partial {\bf D}}}} \right|_{{\bf C}={\bf D}={\bf I}}} = {\bf 0}.
\end{aligned}
\end{equation}
\end{linenomath*}
In addition,  Helmholtz free energy potential ${{ \psi }^{e }}$ is assumed to remain non-negative for all admissible deformations. Since verifying this requirement globally is difficult, particularly for data-driven formulations \cite{linden2023neural}, we evaluate it numerically for one representative numerical example.
\subsection{Non-associative integrity evolution}\label{damage_evol}

To complete the constitutive equations, we formulate a non-associative evolution law for the integrity tensor ${\bf D}$ in terms of the thermodynamic force ${\bf y}$ defined in \eqref{b6}. In the non-associative theory, the damage flow potential $g\left({\bf y},{\bf D}\right)$ is specified independently of the loading function $f\left({\bf y},r\right)$, where $r$ denotes the damage threshold. The integrity tensor and the damage threshold $r$ evolve through the same damage multiplier $\dot\gamma$ according to
\begin{linenomath*}
\begin{equation}\label{ND6}
\begin{aligned}
{\bf{\dot D}}
&=\dot\gamma\frac{\partial g\left({\bf y},{\bf D}\right)}{\partial{\bf y}},\\
\dot r&=\dot\gamma.
\end{aligned}
\end{equation}
\end{linenomath*}
To account for loading and unloading, the KKT conditions are employed
\begin{linenomath*}
\begin{equation}\label{ND3}
\begin{aligned}
f\left({\bf y},r\right)\leq0,
\,\,\,
\dot\gamma\geq0,
\,\,\,
\dot\gamma f\left({\bf y},r\right)=0.
\end{aligned}
\end{equation}
\end{linenomath*}
When $f<0$, the multiplier is zero and both ${\bf D}$ and $r$ remain fixed. During active degradation, $f$ remains zero and the multiplier is determined from the evolution laws \eqref{ND6} together with the consistency condition
\begin{linenomath*}
\begin{equation}\label{ND4}
\begin{aligned}
\dot f=0.
\end{aligned}
\end{equation}
\end{linenomath*}

To satisfy the Clausius--Duhem inequality $\eqref{b5}_2$, we take the damage flow potential $g$ to be differentiable and convex in ${\bf y}$ and to attain a global minimum at ${\bf y}={\bf 0}$ for each fixed admissible ${\bf D}$ \cite{lemaitre1994mechanics}. These properties give ${\bf y}:\partial g/\partial{\bf y}\geq g\left({\bf y},{\bf D}\right)-g\left({\bf 0},{\bf D}\right)\geq0$, and thus,  the evolution law \eqref{ND6} yields non-negative dissipation ${\bf y}:{\bf{\dot D}}\geq0$ for $\dot\gamma\geq0$.

Also, to represent damage irreversibility, the directional integrity ${\bf n}^T{\bf D}{\bf n}$ is assumed to be non-increasing in time for every fixed material direction ${\bf n} \in \mathbb{R}^3$. In view of \eqref{ND6}, this requirement is satisfied when we have
\begin{linenomath*}
\begin{equation}\label{D10}
\begin{aligned}
{\bf n}^T\frac{\partial g}{\partial{\bf y}}{\bf n}\leq0,
\,\,\,
\forall{\bf n}\ne{\bf 0},
\,\,\,
{\bf n}\in\mathbb R^3.
\end{aligned}
\end{equation}
\end{linenomath*}

Similar to the case of the Helmholtz free energy, one way to represent the damage flow potential is to express it as an isotropic scalar function of its two symmetric tensor arguments in terms of the following ten invariants \cite{smith1971isotropic,menzel2001theoretical}
\begin{linenomath*}
\begin{equation}\label{ND8}
\begin{aligned}
&I_1^g=\mathrm{tr}\left({\bf D}\right),\,\,\,
I_2^g=\mathrm{tr}\left({\bf D}^2\right),\,\,\,
I_3^g=\mathrm{tr}\left({\bf D}^3\right),\,\,\,
I_4^g=\mathrm{tr}\left({\bf y}\right),\,\,\,
I_5^g=\mathrm{tr}\left({\bf y}^2\right),\\
&I_6^g=\mathrm{tr}\left({\bf y}^3\right),\,\,\,
I_7^g=\mathrm{tr}\left({\bf yD}\right),\,\,\,
I_8^g=\mathrm{tr}\left({\bf D}^2{\bf y}\right),\,\,\,
I_9^g=\mathrm{tr}\left({\bf y}^2{\bf D}\right),\,\,\,
I_{10}^g=\mathrm{tr}\left(\left({\bf Dy}\right)^2\right).
\end{aligned}
\end{equation}
\end{linenomath*}
For fixed positive definite ${\bf D}$, all invariants in \eqref{ND8} are convex in ${\bf y}$ except $I_6^g$, as ${\bf y}$ can be indefinite.  However, using the remaining invariants in $g$ can still violate the irreversibility condition \eqref{D10}. To fulfill the convexity and irreversibility simultaneously, we first introduce the following modified invariants, where $\|\cdot\|_F$ denotes the Frobenius norm
\begin{linenomath*}
\begin{equation}\label{ND8-modified}
\begin{aligned}
\widehat I_4^g&=\langle-\mathrm{tr}\left({\bf y}\right)\rangle_+^2,
&\widehat I_5^g&=\|{\bf y}_{-}\|_F^2,\\
\widehat I_7^g&=\langle-\mathrm{tr}\left({\bf yD}\right)\rangle_+^2,
&\widehat I_8^g&=\langle-\mathrm{tr}\left({\bf yD}^2\right)\rangle_+^2,\\
\widehat I_9^g&=\|\left(\hat{\bf D}^{1/2}{\bf y}\hat{\bf D}^{1/2}\right)_{-}\|_F^2,
&\widehat I_{10}^g&=\|\left({\bf D}^{1/2}{\bf y}{\bf D}^{1/2}\right)_{-}\|_F^2,
\end{aligned}
\end{equation}
\end{linenomath*}
in which $\hat{\bf D}={\bf D}+\det\left({\bf D}\right){\bf I}$. Each modified invariant is convex and continuously differentiable in ${\bf y}$ for fixed admissible ${\bf D}$, with a negative semidefinite force gradient that vanishes at ${\bf y}={\bf 0}$. According to the sufficient condition mentioned above, composing these invariants with a convex function that is non-decreasing in each input yields a flow potential that is convex in ${\bf y}$ and satisfies \eqref{D10}. Moreover, by convexity, the vanishing force gradient of $g$ at ${\bf y}={\bf 0}$  makes zero force a global minimizer, fulfilling non-negativity of the dissipation rate for $\dot \gamma \ge 0$. These properties are established in Appendix \ref{app:flow_convexity_irreversibility}.

To prevent the integrity tensor $\mathbf{D}$ from developing negative eigenvalues, we impose the following boundary condition on the continuous evolution law
\begin{linenomath*}
\begin{equation}\label{D9}
\begin{aligned}
{\bf n}^{T}\frac{\partial g}{\partial{\bf y}}{\bf n}=0
\,\,\,\text{whenever}\,\,\,
{\bf D}{\bf n}={\bf 0},
\,\,\,
{\bf n}\ne{\bf 0}. 
\end{aligned}
\end{equation}
\end{linenomath*}
The two-network formulation of $g$ in Section \ref{data_driven_framework} satisfies \eqref{D9} by construction.

For the numerical update, we apply the backward-Euler method to \eqref{ND6} during active damage over the increment from time steps $t_n$ to $t_{n+1}$, which gives
\begin{linenomath*}
\begin{equation}\label{ND10-BE}
\begin{aligned}
&{\bf D}_{n+1}
={\bf D}_n+\Delta\gamma_{n+1}
\frac{\partial g}{\partial{\bf y}}
\left({\bf y}_{n+1},{\bf D}_{n+1}\right),\\
&r_{n+1}=r_n+\Delta\gamma_{n+1},\\
&f\left({\bf y}_{n+1},r_{n+1}\right)=0,
\end{aligned}
\end{equation}
\end{linenomath*}
where ${\bf y}_{n+1}={\bf y}\left({\bf C}_{n+1},{\bf D}_{n+1}\right)$. The coupled nonlinear system \eqref{ND10-BE} is solved using the Newton--Raphson method.

\section{Data-driven framework}\label{data_driven_framework}
This section presents the data-driven representations of the Helmholtz free energy, damage flow potential, and loading function. 
\subsection{Helmholtz free energy representation}
In this study, the data-driven Helmholtz free energy of an incompressible solid is expressed as
\begin{linenomath*}
\begin{equation}\label{DD0}
\begin{aligned}
\psi^e\left({\bf C},{\bf D}\right)={}&\psi_1\left(I_1^\psi\right)+\psi_2\left(I_2^\psi\right)
+\psi_3\left(I_3^\psi\right)+\psi_3\left(I_4^\psi\right)
+\psi_4\left(I_5^\psi\right)+\psi_4\left(I_6^\psi\right)
+\beta\,\,\,\mathrm{tr}\left({\bf D}\right)+\psi_0
+p_{\mathrm{pr}}\left(\sqrt{\det{\bf C}}-1\right),
\end{aligned}
\end{equation}
\end{linenomath*}
where $p_{\mathrm{pr}}$ is the Lagrange multiplier enforcing incompressibility, and $\beta$ and $\psi_0$ are normalization parameters to be determined in the sequel. The scalar functions $\psi_i$, $i=1,2,3,4$, are convex and non-decreasing. This restriction is adopted since the invariants are nonlinear functions of the polyconvex arguments. The same network $\psi_3$ is applied to the quadratic pair $\left(I_3^\psi,I_4^\psi\right)$, while $\psi_4$ is shared by the cubic pair $\left(I_5^\psi,I_6^\psi\right)$.  \eqref{DD0} facilitates the enforcement of the vanishing conditions for the stress and the thermodynamic force.  Each scalar function is represented by a monotone ICNN, with non-negative weights parameterized through the softplus function. The trainable parameters of the four ICNNs $\psi_1,\ldots,\psi_4$ are collected in $\boldsymbol\theta_\psi$.

The second Piola--Kirchhoff stress and the thermodynamic force conjugate to ${\bf D}$ follow as
\begin{linenomath*}
\begin{equation}\label{DD1}
\begin{aligned}
\frac{1}{2}{\bf S}
&=\psi_1'\left(I_1^\psi\right){\bf D}
-\psi_2'\left(I_2^\psi\right){\bf C}^{-1}{\bf D}{\bf C}^{-1}
+2\psi_3'\left(I_3^\psi\right){\bf D}{\bf C}{\bf D}
-2\psi_3'\left(I_4^\psi\right){\bf C}^{-1}{\bf D}{\bf C}^{-1}{\bf D}{\bf C}^{-1}\\
&\,\,\,+3\psi_4'\left(I_5^\psi\right){\bf D}{\bf C}{\bf D}{\bf C}{\bf D}
-3\psi_4'\left(I_6^\psi\right){\bf C}^{-1}{\bf D}{\bf C}^{-1}{\bf D}{\bf C}^{-1}{\bf D}{\bf C}^{-1}
+\frac{p_{\mathrm{pr}}}{2}{\bf C}^{-1},
\end{aligned}
\end{equation}
\end{linenomath*}
and
\begin{linenomath*}
\begin{equation}\label{DD2}
\begin{aligned}
{\bf y}
&=-\left(\psi_1'\left(I_1^\psi\right)\left({\bf C}-{\bf I}\right)
+\psi_2'\left(I_2^\psi\right)\left({\bf C}^{-1}-{\bf I}\right)
+2\psi_3'\left(I_3^\psi\right){\bf C}{\bf D}{\bf C}
+2\psi_3'\left(I_4^\psi\right){\bf C}^{-1}{\bf D}{\bf C}^{-1}\right.\\
&\left.\,\,\,+3\psi_4'\left(I_5^\psi\right){\bf C}{\bf D}{\bf C}{\bf D}{\bf C}
+3\psi_4'\left(I_6^\psi\right){\bf C}^{-1}{\bf D}{\bf C}^{-1}{\bf D}{\bf C}^{-1}
+\beta{\bf I}\right),
\end{aligned}
\end{equation}
\end{linenomath*}
where the superscript prime denotes differentiation of the function with respect to its arguments. The Cauchy stress ($\boldsymbol{\sigma}$) and first Piola--Kirchhoff stress (${\bf P}$) under incompressibility are obtained from the second Piola--Kirchhoff stress as
\begin{linenomath*}
\begin{equation}\label{DD-stress-measures}
\begin{aligned}
\boldsymbol{\sigma}&={\bf F}{\bf S}{\bf F}^{T},\,\,\,
{\bf P}={\bf F}{\bf S}.
\end{aligned}
\end{equation}
\end{linenomath*}
To fulfill the normalization conditions \eqref{b15-2}, normalization parameters and slope constraint are defined as follows
\begin{linenomath*}
\begin{equation}\label{DD3}
\begin{aligned}
&\beta=-4\psi_3'\left(3\right)-6\psi_4'\left(3\right),\\
&\psi_0=-\left(\psi_1\left(0\right)+\psi_2\left(0\right)+2\psi_3\left(3\right)+2\psi_4\left(3\right)+3\beta\right),\\
&\psi_1'\left(0\right)=\psi_2'\left(0\right).
\end{aligned}
\end{equation}
\end{linenomath*}
$\eqref{DD3}_3$ is enforced through a penalty term, whereas $\eqref{DD3}_{1,2}$ identically satisfy $\eqref{b15-2}_{3,1}$, respectively. It is noted that the stress-free condition can also be satisfied identically by adding suitable terms to the Helmholtz free energy \cite{linden2023neural,jadoon2025inverse,amiri2025physics}. In the present formulation, requiring the stress to vanish at ${\bf C}={\bf I}$ for every admissible integrity state reduces to the single scalar condition $\eqref{DD3}_3$. Hence,  we impose this condition weakly by penalizing the slope mismatch during training. 
\subsection{Damage flow representation}
The damage flow potential is represented by two partially input-convex neural networks (PICNNs). The two PICNNs share the integrity input ${\bf x}_D$ and use separate groups ${\bf h}_0$ and ${\bf h}_1$ of the modified force-dependent invariants in \eqref{ND8-modified}, defined as
\begin{linenomath*}
\begin{equation}\label{DD10}
\begin{aligned}
{\bf x}_D&=\left(\mathrm{tr}\left({\bf D}\right),\,\,\,\mathrm{tr}\left({\bf D}^2\right),\,\,\,\det\left({\bf D}\right)\right),\\
{\bf h}_0&=\left(\widehat I_4^g,\,\,\,\widehat I_5^g\right),\\
{\bf h}_1&=\left(\widehat I_7^g,\,\,\,\widehat I_8^g,\,\,\,\widehat I_9^g,\,\,\,\widehat I_{10}^g\right).
\end{aligned}
\end{equation}
\end{linenomath*}
The auxiliary potential is therefore written as
\begin{linenomath*}
\begin{equation}\label{DD11}
\begin{aligned}
\bar g\left({\bf y},{\bf D}\right)
=\det\left({\bf D}\right)\,\,\,\bar g_0\left({\bf x}_D,{\bf h}_0\right)
+\bar g_1\left({\bf x}_D,{\bf h}_1\right),
\end{aligned}
\end{equation}
\end{linenomath*}
where both PICNNs are convex and non-decreasing in all force-dependent inputs, while no convexity or monotonicity restriction is imposed on their dependence on ${\bf x}_D$. $\boldsymbol\theta_g$ denotes the trainable parameters of both PICNN branches, $\bar g_0$ and $\bar g_1$. The arrangement of the invariants in \eqref{ND8-modified} into two branches is motivated by the condition \eqref{D9}. When ${\bf D}{\bf n}={\bf 0}$ for a nonzero ${\bf n}$, the determinant factor makes the force gradient of the first branch vanish, and the mixed invariants in the second branch give zero flow along ${\bf n}$. Now,  we define $g$ as
\begin{linenomath*}
\begin{equation}\label{DD12}
\begin{aligned}
g\left({\bf y},{\bf D}\right)=\bar g\left({\bf y},{\bf D}\right)-\bar g\left({\bf 0},{\bf D}\right),
\end{aligned}
\end{equation}
\end{linenomath*}

which is the normalized $\bar g$ at $\bf y=0$.

\subsection{Loading function representation}

In this study, the loading function is defined as
\begin{linenomath*}
\begin{equation}\label{DD8}
\begin{aligned}
f\left({\bf y},r\right)=\varphi\left(c_y\,\,\,{\bf y}:{\bf y}\right)-r,
\end{aligned}
\end{equation}
\end{linenomath*}
where $\varphi$ is a convex and non-decreasing scalar ICNN shifted such that $\varphi\left({\bf 0}\right)=0$ and $0\le c_y\le1$ is a trainable regularizing parameter to control the magnitude of ${\bf y}:{\bf y}$. We write $\boldsymbol\theta_f$ for the parameters of $\varphi$ together with the scale $c_y$. The quadratic invariant ${\bf y}:{\bf y}$ is used to construct the loading function directly from the tensorial thermodynamic force while preserving rotational invariance. Since ${\bf y}:{\bf y}$ is convex nonlinear in ${\bf y}$, composing it with a convex and non-decreasing function preserves convexity of $\varphi$ with respect to ${\bf y}$. This provides a convex threshold surface that separates loading and unloading regimes.

\begin{figure}[htbp]
    \centering
    \makebox[\textwidth][c]{%
        \includegraphics[width=1.0\textwidth]{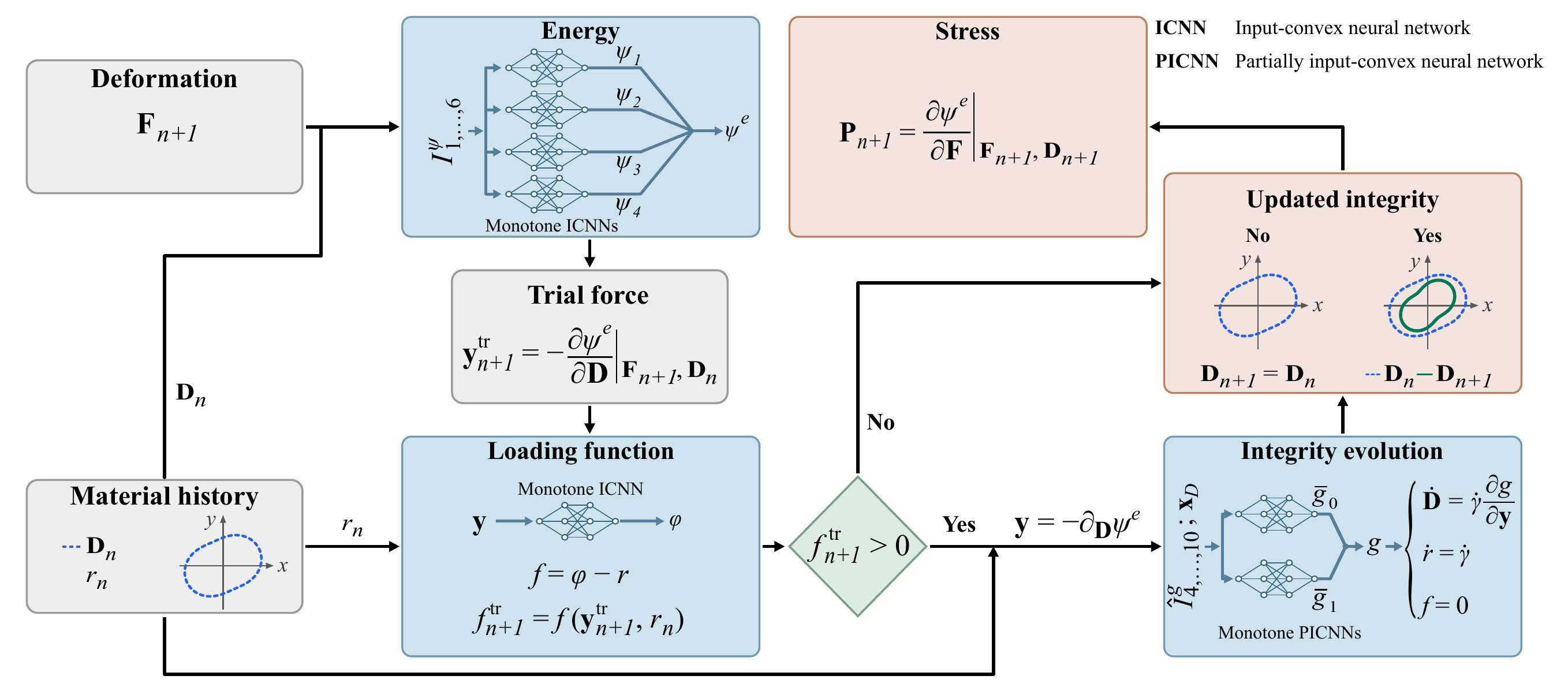}
    }
    \caption{Data-Driven Tensorial Damage Model: From Deformation to Stress.}
    \label{sch:constitutive_update}
\end{figure}

Fig. \ref{sch:constitutive_update} shows the steps of the proposed tensorial data-driven method from updated deformation to calculation of the stress.

\section{Training procedure}\label{training_strategy}
After introducing the data-driven formulation of the tensorial damage framework, we describe the training procedure in this section. Since identifying the constitutive parameters involves a strongly coupled optimization problem and their initial values may be far from the optimal ones, we propose a staged training strategy consisting of a decoupled training stage followed by a coupled training stage. In the decoupled stage, the energy functions, along with a latent integrity function, are initially approximated to capture the stress data. The resulting latent integrity function is then used to initialize the damage flow potential and loading function, where the constitutive evolution is approximated by an explicit update with a linearized consistency equation, hereafter called the explicit linearized update (see Appendix \ref{approx_update}). Using this approximation, the damage flow potential and loading function are subsequently trained while the Helmholtz free energy remains fixed up to a trainable positive scale factor. In the coupled stage, the same update is initially employed to train the energy functions, damage flow potential, and loading function jointly. Finally, fully coupled training based on the backward-Euler scheme and the Newton--Raphson method is performed to fine-tune the model parameters.

\FloatBarrier

In what follows, the training objectives are written for a single loading history, with $n$ denoting the previous state and $n+1$ the updated state at the prescribed deformation. The superscripts $E$, ${\rm pre}$ denote energy and latent integrity training, damage initialization, respectively. Furthermore, the superscripts ${\rm tr}$ and ${\rm lin}$ denote a trial quantity and the multiplier from the explicit linearized update, respectively. The superscripts ${\rm pred}$ and ${\rm data}$ distinguish predicted and reference stresses. The stress losses include all components of the first Piola--Kirchhoff stress tensor $\bf P$.

\subsection{Decoupled stage}
We begin with the Helmholtz free energy and latent integrity training step.   
\subsubsection{Helmholtz free energy and latent integrity training}
The first step approximates $\boldsymbol\theta_\psi$ together with an auxiliary map that infers a latent integrity history from the stress data. The goal is to define a simplified  damage model that is close to steps of the tensorial theory mentioned earlier to obtain an appropriate approximation of the energy function. To this end, we use the kinematic loading measure $\kappa=\mathrm{tr}\left({\bf C}-{\bf I}\right)$. The latent integrity is updated when $\kappa_{n+1}>\max_{0\leq j\leq n}\kappa_j$.  According to the tensorial framework, during active damage, the integrity rate should be governed by the negative semidefinite tensor $\partial g/\partial{\bf y}$ through the evolution law \eqref{ND6}. This motivates the following strategy to approximate damage during this first part of training via the latent integrity increment
\begin{linenomath*}
\begin{equation}\label{TR1}
\begin{aligned}
\Delta{\bf D}_{n+1}^{E}
=-\left({\bf D}_n^{E}\right)^{1/2}{\bf M}\left({\bf D}_n^{E}\right)^{1/2},
\end{aligned}
\end{equation}
\end{linenomath*}
or
\begin{linenomath*}
\begin{equation}\label{TR1-state}
\begin{aligned}
{\bf D}_{n+1}^{E}
=\left({\bf D}_n^{E}\right)^{1/2}\left({\bf I}-{\bf M}\right)\left({\bf D}_n^{E}\right)^{1/2},
\end{aligned}
\end{equation}
\end{linenomath*}
where the symmetric positive definite tensor ${\bf M}$ is parameterized by eigenvalues in $\left(0,1\right)$ and a rotation tensor ${\bf Q}$ that defines its principal directions. The latter can be expressed as
\begin{linenomath*}
\begin{equation}\label{TR1-rotation}
\begin{aligned}
{\bf Q}=\exp\left(\left({\bf w}\right)_{\times}\right),
\end{aligned}
\end{equation}
\end{linenomath*}
where ${\bf w}\in\mathbb R^3$ is the axial vector of the skew-symmetric tensor $\left({\bf w}\right)_{\times}$. Now,  parameterizing  the eigenvalues by ${\bf m}\in\mathbb R^3$, one can write
\begin{linenomath*}
\begin{equation}\label{TR1-spectral}
\begin{aligned}
{\bf M}
={\bf Q}\,\,\,\mathrm{diag}\left(\mathrm{sigmoid}\left({\bf m}\right)\right){\bf Q}^{T},
\,\,\,0<\mathrm{sigmoid}\left(m_i\right)<1,\,\,\,i=1,2,3.
\end{aligned}
\end{equation}
\end{linenomath*}
The six components of ${\bf m}$ and ${\bf w}$ are the outputs of an auxiliary neural network whose inputs are $\kappa_{n+1}$ and the scaled values of the nine invariants in \eqref{ND8} that are convex in ${\bf y}$. These invariants are evaluated at $\left({\bf y}_{n+1}^{E,{\rm tr}},{\bf D}_n^{E}\right)$, where ${\bf y}_{n+1}^{E,{\rm tr}}={\bf y}\left({\bf C}_{n+1},{\bf D}_n^{E}\right)$. From \eqref{TR1-spectral}, for a positive definite ${\bf D}_n^{E}$, the updated integrity satisfies
\begin{linenomath*}
\begin{equation}\label{TR1-update}
\begin{aligned}
&{\bf 0}\prec{\bf D}_{n+1}^{E}\prec{\bf D}_n^{E}.
\end{aligned}
\end{equation}
\end{linenomath*}

The energy step objective  is defined as
\begin{linenomath*}
	\begin{equation}\label{TR2}
		\begin{aligned}
			\mathcal L_E
			=\mathcal L_{P}^{E}
			+w_{\rm dis}\mathcal L_{\rm dis}
			+w_{\rm det}\mathcal L_{\rm det}
			+w_{0}^{E}\mathcal L_{0}^{2}
			+w_{\rm sp}\mathcal L_{\rm sp},
		\end{aligned}
	\end{equation}
\end{linenomath*}
where $w_{\rm dis}$, $w_{\rm det}$, $w_0^E$, and $w_{\rm sp}$ are positive penalty weights. The first term measures the discrepancy between the predicted stress and the stress data
\begin{linenomath*}
	\begin{equation}\label{TR3}
\begin{aligned}
		\mathcal L_{P}^{E}
		=\sum_n\sum_{1\leq i, J\leq 3}
		\left(P_{iJ,n+1}^{\rm pred}-P_{iJ,n+1}^{\rm data}\right)^2.
\end{aligned}
	\end{equation}
\end{linenomath*}
The second term weakly enforces an approximate form of the non-negative dissipation condition:
\begin{linenomath*}
	\begin{equation}\label{TR3-dis}
		\begin{aligned}
			\mathcal L_{\rm dis}
			=\sum_n
			\left\langle-\frac{1}{2}
			\left({\bf y}_n^{E}+{\bf y}_{n+1}^{E}\right):
			\left({\bf D}_{n+1}^{E}-{\bf D}_n^{E}\right)\right\rangle_+^2,
		\end{aligned}
	\end{equation}
\end{linenomath*}
The third term penalizes near-singular integrity through the determinant of ${\bf D}^{E}$ evaluated at a prescribed step:
\begin{linenomath*}
	\begin{equation}\label{TR3-det}
\begin{aligned}
		\mathcal L_{\rm det}=-\log\det\left({\bf D}^{E}\right).
\end{aligned}
	\end{equation}
\end{linenomath*}
The fourth term weakly enforces the zero-stress condition through the mismatch
\begin{linenomath*}
	\begin{equation}\label{TR3-zero}
		\begin{aligned}
			\mathcal L_{0}
			=\left|\psi_1'\left(0\right)-\psi_2'\left(0\right)\right|.
		\end{aligned}
	\end{equation}
\end{linenomath*}
The last term, $\mathcal L_{\rm sp}$, is introduced to promote consistency between the latent integrity increment and the constitutive update. By the chain rule, the integrity tensor increment lies in the span of the gradients of the modified force-dependent invariants. As shown in Appendix \ref{app:latent_span}, the original and modified invariant gradients span the same space for a nonzero negative semidefinite ${\bf y}$ and a positive definite ${\bf D}$. Since irreversibility is already ensured by \eqref{TR1-update} and the objective of this training step is to obtain an initial approximation of the Helmholtz free energy, we use the original invariant gradients, which provide a nonzero span for any ${\bf y}$ during training. Accordingly, $\mathcal L_{\rm sp}$ favors latent integrity increments that can be approximated by a linear combination of the gradients of the selected invariants in \eqref{ND8}. The corresponding loss is defined in Appendix \ref{app:latent_span}.

\subsubsection{Initialization of the damage evolution}
In the next training step, we leverage the previously inferred latent integrity history to find suitable parameters of the loading
function and damage flow potential. Here,
$\boldsymbol\theta_\psi$, the free energy parameters, remain fixed. Considering the explicit linearized update, the increment for active damage in terms of the dissipation potential becomes
\begin{linenomath*}
\begin{equation}\label{TR6}
\begin{aligned}
\Delta{\bf D}_{n+1}^{\rm pre}
&=\Delta\gamma_{n+1}^{\rm pre}
\frac{\partial g}{\partial{\bf y}}
\left({\bf y}_{n+1}^{E,\mathrm{tr}},{\bf D}_n^{E}\right),
\end{aligned}
\end{equation}
\end{linenomath*}
where $\Delta\gamma_{n+1}^{\rm pre}$ is computed from the linearized consistency equation using \eqref{DD16-1}. The training objective for this stage is then defined as tuning the parameters $\boldsymbol\theta_g$ and  $\boldsymbol\theta_f$ of the flow potential and loading function such that they reproduce the latent integrity history of the previous stage,
\begin{linenomath*}
\begin{equation}\label{TR7}
\begin{aligned}
\mathcal L_{\rm pre}
=\sum_n
\left\|
\Delta{\bf D}_{n+1}^{\rm pre}-\Delta{\bf D}_{n+1}^{E} \,
\right\|^2.
\end{aligned}
\end{equation}
\end{linenomath*}

\subsubsection{ Damage training}
In the third step, the focus remains on the flow and loading functions, but the training is based on the discrepancy
between the predicted stress and the stress data. Note that at this point, the latent integrity evolution is no longer used. 
The internal variables $\left({\bf D}_{n+1},r_{n+1}\right)$
are computed using the explicit linearized update \eqref{DD17}.
The Helmholtz free energy remains fixed up to a trainable positive scale factor while
$\boldsymbol\theta_g$ and $\boldsymbol\theta_f$ are optimized. The stress loss is defined as
\begin{linenomath*}
\begin{equation}\label{TR8}
\begin{aligned}
\mathcal L_{P}
&=\sum_n\sum_{1\leq i,J\leq 3}
\frac{\left(P_{iJ,n+1}^{\rm pred}
-P_{iJ,n+1}^{\rm data}\right)^2}{W_{iJ}},\\
W_{iJ}
&=\begin{cases}
P_{iJ,\max}, & P_{iJ,\max}>0,\\
1, & P_{iJ,\max}=0,
\end{cases}
\,\,\,
P_{iJ,\max}=\max_n\left|P_{iJ,n+1}^{\rm data}\right|.
\end{aligned}
\end{equation}
\end{linenomath*}
This loss is supplemented by a penalty for values of the consistency denominator $-R_{n+1}'\left(0\right)$ in \eqref{DD16-1} below the threshold $\delta_{\min}>0$. Averaging this penalty over the set $\mathcal A$ of active update indices gives
\begin{linenomath*}
\begin{equation}\label{TR9}
\begin{aligned}
\mathcal L_{\rm den}
&=\frac{1}{|\mathcal A|}
\sum_{n\in\mathcal A}
\left\langle\delta_{\min}+R_{n+1}'\left(0\right)\right\rangle_+^2.
\end{aligned}
\end{equation}
\end{linenomath*}
We also note that a close fit to the stress history may admit abrupt changes in the damage flow. To discourage such irregular evolution, three additional terms regularize changes in the magnitude, direction, and directional curvature of the damage flow. Let ${\bf V}_{n+1}=\partial g/\partial{\bf y}$ be the flow tensor used in the update to $n+1$ and $\widehat{\bf V}_{n+1}={\bf V}_{n+1}/\|{\bf V}_{n+1}\|_F$ the corresponding normalized direction. The change in direction is $\Delta\widehat{\bf V}_{n+1}=\widehat{\bf V}_{n+1}-\widehat{\bf V}_n$. The sets $\mathcal A_2$ and $\mathcal A_3$ contain the indices $n$ for which the update to $n+1$ completes two and three consecutive active loading increments, respectively. The terms are
\begin{linenomath*}
\begin{equation}\label{TR:flow_regularization}
\begin{aligned}
\mathcal L_{\rm mag}
&=\frac{1}{|\mathcal A_2|}\sum_{n\in\mathcal A_2}
\left(\log\frac{\|{\bf V}_{n+1}\|_F}{\|{\bf V}_n\|_F}\right)^2,\\
\mathcal L_{\rm dir}
&=\frac{1}{|\mathcal A_2|}\sum_{n\in\mathcal A_2}
\|\Delta\widehat{\bf V}_{n+1}\|_F^2,\\
\mathcal L_{\rm curv}
&=\frac{1}{|\mathcal A_2|}\sum_{n\in\mathcal A_3}
\|\Delta\widehat{\bf V}_{n+1}-\Delta\widehat{\bf V}_n\|_F^2.
\end{aligned}
\end{equation}
\end{linenomath*}
The decoupled objective is then defined as
\begin{linenomath*}
\begin{equation}\label{TR10}
\begin{aligned}
\mathcal L_D=\mathcal L_{P}+w_{\rm den}\mathcal L_{\rm den}
+w_{\rm mag}\mathcal L_{\rm mag}+w_{\rm dir}\mathcal L_{\rm dir}
+w_{\rm curv}\mathcal L_{\rm curv}.
\end{aligned}
\end{equation}
\end{linenomath*}
Here, $w_{\rm den}$ is the weight of the consistency denominator penalty, and $w_{\rm mag}$, $w_{\rm dir}$, and $w_{\rm curv}$ are the weights of the flow magnitude, direction, and directional curvature penalties, respectively.

\subsection{Coupled stage}
Here, the energy network parameters are optimized jointly with the flow and loading parameters using the explicit linearized update described in Appendix \ref{approx_update} to reduce the cost of evaluating the complete loading history. The final stage fine-tunes these parameters using the backward-Euler equations solved by Newton--Raphson. Both stages use the objective
\begin{linenomath*}
\begin{equation}\label{TR11}
\begin{aligned}
\mathcal L_C=\mathcal L_{P}+w_{\rm den}\mathcal L_{\rm den}
+w_{\rm mag}\mathcal L_{\rm mag}+w_{\rm dir}\mathcal L_{\rm dir}
+w_{\rm curv}\mathcal L_{\rm curv}+w_0\mathcal L_0.
\end{aligned}
\end{equation}
\end{linenomath*}

\section{Numerical results}\label{numerical_results}
The performance and features of the proposed method are examined in this section. In the first three examples, the proposed model is trained using synthetic data. The first example considers pseudo-elastic softening under simple shear loading. The second example considers sequential multidirectional loading and unloading. The third example assesses loading-mode generalization on unseen mixed-mode histories. In addition, the model is trained using experimental data from cyclic tests on a double-network hydrogel reported in Ref. \cite{mai2018distinctive}. The trained model is then incorporated into a gradient-enhanced damage formulation to demonstrate its application in finite element simulations. All predictions use the fully implicit backward-Euler update solved by the Newton--Raphson method.

The same network architectures are used in all four examples. Each of the four energy ICNNs and the loading ICNN has layer widths $\left(1,3,3,1\right)$, and the auxiliary network used to infer the latent integrity has widths $\left(10,7,7,6\right)$. In both flow PICNNs, the unrestricted conditioning path for ${\bf x}_D$ has widths $\left(3,5,1\right)$. The convex paths for ${\bf h}_0$ and ${\bf h}_1$ have widths $\left(2,6,6,1\right)$ and $\left(4,6,6,1\right)$, respectively.

The energy objective uses $w_{\rm dis}=10^3$, $w_{\rm det}=10^{-1}$, $w_0^E=10^3$, and $w_{\rm sp}=10^2$ in all examples. The determinant penalty is evaluated at increment 500 of each history, or at the final increment for shorter histories. The nine invariant inputs to the auxiliary network are divided by a factor of $10$. In the decoupled and coupled stages, the consistency denominator penalty uses $\delta_{\min}=0.5$ and $w_{\rm den}=10^3$. In both coupled stages, the weight $w_0$ of the vanishing-stress penalty $\mathcal L_0$ is $1$ for shear and multidirectional examples and $100$ for the loading-mode generalization and hydrogel examples. The flow-regularization weights are specified with each example.

We use Adam with $60{,}000$, $2{,}000$, $1{,}500$, $6{,}000$, and $2{,}000$ epochs for energy training, damage initialization, decoupled damage training, coupled training with the explicit linearized update, and coupled training with the backward-Euler update, respectively, in all examples. All prescribed loading and unloading branches are linear in time.

\subsection{Synthetic results}
\subsubsection{Analytical shear benchmarks}
\begin{figure}[h!]
    \centering
    \begin{adjustbox}{center}
        \includegraphics[width=0.86\textwidth]{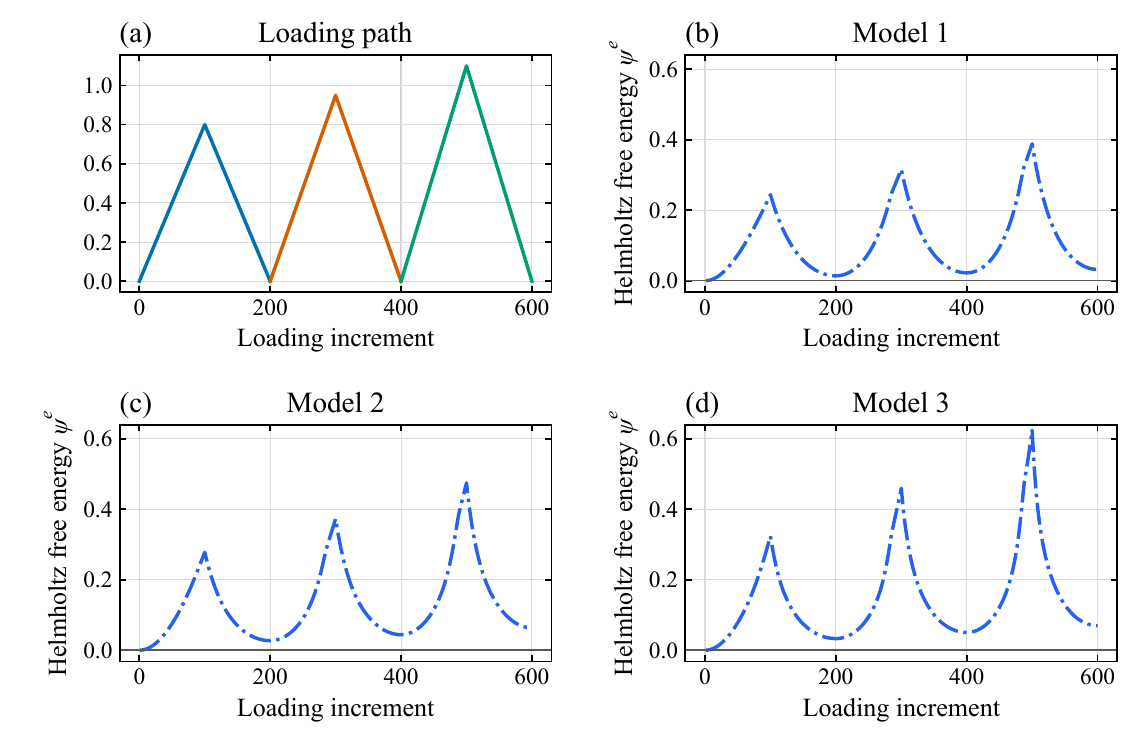}
    \end{adjustbox}
    \caption{(a) Prescribed shear loading path, with colors indicating successive cycles with peak shear values of $0.80$, $0.95$, and $1.10$. Panels (b), (c), and (d) show the learned Helmholtz free energy for the linear, quadratic, and exponential models, respectively.}
    \label{fig:synthetic_dorfmann_energy}
\end{figure}

The first example considers three incompressible pseudo-elastic models subjected to three successive simple-shear cycles with increasing amplitudes. Each shear cycle has 100 loading and 100 unloading increments. The benchmarks use the directional pseudo-elastic softening law of Ref. \cite{dorfmann2012symmetry}. For the shear history shown in Fig. \ref{fig:synthetic_dorfmann_energy}, the deformation gradient is prescribed in terms of the shear component $\gamma_{\rm sh}$ as follows
\begin{linenomath*}
\begin{equation}\label{NR2}
\begin{aligned}
{\bf F}\left(\gamma_{\rm sh}\right)=
\left[\begin{matrix}
1&\gamma_{\rm sh}&0\\
0&1&0\\
0&0&1
\end{matrix}\right].
\end{aligned}
\end{equation}
\end{linenomath*}
\begin{figure}[!b]
    \centering
    \begin{adjustbox}{center}
        \includegraphics[width=0.98\textwidth]{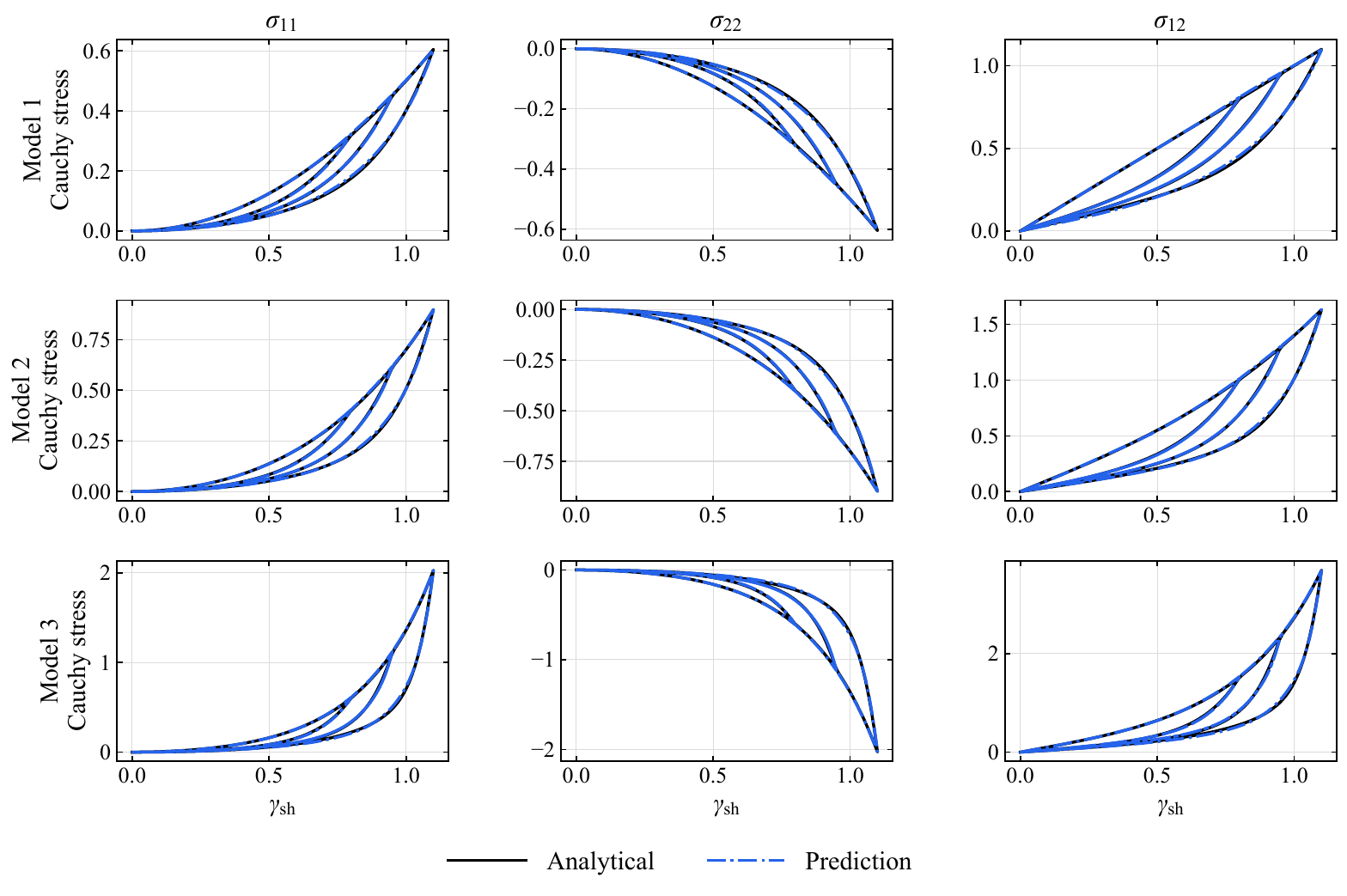}
    \end{adjustbox}
    \caption{Comparison of the responses of the closed-form pseudo-elastic models with the predictions of the proposed data-driven tensorial damage model under shear loading. Rows correspond to the three elastic branches, and columns show $\sigma_{11}$, $\sigma_{22}$, and $\sigma_{12}$.}
    \label{fig:synthetic_dorfmann}
\end{figure}

In this example, we consider three different elastic models as benchmarks, namely linear, quadratic, and exponential, along with the same damage model. Using the Cartesian basis vectors ${\bf E}_I$ of the reference configuration, we define the directional deformation measures and the corresponding elastic benchmarks as follows
\begin{linenomath*}
\begin{equation}\label{NR3}
\begin{aligned}
q_I&={\bf E}_I^T\left({\bf C}+{\bf C}^{-1}\right){\bf E}_I-2,\\
\psi_I^{\left(1\right)}&=\frac{\mu}{4}q_I,\,\,\,
\psi_I^{\left(2\right)}=\frac{\mu}{4}\left(q_I+c_2q_I^2\right),\,\,\,
\psi_I^{\left(3\right)}=\frac{\mu}{4c_3}\left(\exp\left(c_3q_I\right)-1\right).
\end{aligned}
\end{equation}
\end{linenomath*}
The directional softening law is
\begin{linenomath*}
\begin{equation}\label{NR4}
\begin{aligned}
M_I\left(t\right)=\max_{s\leq t}\psi_I^{\left(k\right)}\left(q_I\left(s\right)\right),\,\,\,
\eta_I=1-a\tanh\left(b\left(M_I-\psi_I^{\left(k\right)}\left(q_I\left(t\right)\right)\right)\right),\,\,\,
{\bf D}=\sum_{I=1}^{3}\eta_I{\bf E}_I\otimes{\bf E}_I,
\end{aligned}
\end{equation}
\end{linenomath*}
The total pseudo-elastic energy for model $k$ is
\begin{linenomath*}
\begin{equation}\label{NR4-energy}
\begin{aligned}
\psi^{\left(k\right)}=\sum_{I=1}^{3}\left(
\psi_I^{\left(k\right)}+\frac{a}{b}\log\cosh\left(b\left(M_I-\psi_I^{\left(k\right)}\right)\right)
\right).
\end{aligned}
\end{equation}
\end{linenomath*}
In the undamaged state, this reduces to $\sum_{I=1}^{3}\psi_I^{\left(k\right)}$. Differentiating \eqref{NR4-energy} at fixed $M_I$ gives the Cauchy stress
\begin{linenomath*}
\begin{equation}\label{NR4-stress}
\begin{aligned}
\bm{\sigma}^{\left(k\right)}
&=2\sum_{I=1}^{3}\eta_I\frac{\mathrm d\psi_I^{\left(k\right)}}{\mathrm d q_I}
\left(
\left({\bf F}{\bf E}_I\right)\otimes\left({\bf F}{\bf E}_I\right)
-\left({\bf F}^{-T}{\bf E}_I\right)\otimes\left({\bf F}^{-T}{\bf E}_I\right)
\right)-p{\bf I},
\end{aligned}
\end{equation}
\end{linenomath*}
where the pressure $p$ is chosen to satisfy $\sigma_{33}^{\left(k\right)}=0$. The model parameters are $\mu=1$, $c_2=0.20$, $c_3=1$, $a=0.65$, and $b=6$. All three cycles are used in energy and damage training. The flow-regularization weights are $\left(w_{\rm mag},w_{\rm dir},w_{\rm curv}\right)=\left(0.1,10,100\right)$.

Fig. \ref{fig:synthetic_dorfmann} shows that the learned model closely follows the three loading--unloading cycles for the linear, polynomial, and exponential analytical benchmarks.  Also, the learned energy histories in Fig. \ref{fig:synthetic_dorfmann_energy} remain non-negative along the sampled paths and increase with the larger loading excursions. These comparisons show that the tensorial framework proposed here can reproduce stress-softening responses generated by a completely different constitutive class.

\subsubsection{Sequential multidirectional loading}
The second example examines a continuous sequence of seven biaxial loading--unloading cycles with changing orientation and progressively increasing peak stretch. This example showcases the ability of the proposed framework to capture the anisotropic shrinking of the integrity surface. Crucially, the principal damage directions are not prescribed a priori and can rotate depending on the loading history. To capture such response, we consider a loading angle $\theta$ measured from $X_1$ toward $X_2$. Then, the imposed isochoric deformation gradient in the aligned spatial and reference bases has the component matrix
\begin{linenomath*}
\begin{equation}\label{NR5}
\begin{aligned}
{\bf F}
=\left[
\begin{matrix}
\cos\theta & -\sin\theta & 0\\
\sin\theta & \cos\theta & 0\\
0 & 0 & 1
\end{matrix}
\right]
\left[
\begin{matrix}
\lambda & 0 & 0\\
0 & \lambda^{0.25} & 0\\
0 & 0 & \lambda^{-1.25}
\end{matrix}
\right]
\left[
\begin{matrix}
\cos\theta & \sin\theta & 0\\
-\sin\theta & \cos\theta & 0\\
0 & 0 & 1
\end{matrix}
\right].
\end{aligned}
\end{equation}
\end{linenomath*}
The pairs $\left(\theta,\lambda_{\max}\right)$ are $\left(0^\circ,1.30\right)$, $\left(30^\circ,1.40\right)$, $\left(45^\circ,1.50\right)$, $\left(60^\circ,1.60\right)$, $\left(90^\circ,1.70\right)$, $\left(120^\circ,1.80\right)$, and $\left(150^\circ,1.90\right)$, with $\lambda:1\rightarrow\lambda_{\max}\rightarrow1$ during each cycle. Each loading and unloading branch contains $100$ increments.

The analytical benchmark in this case uses the first four invariants in \eqref{D7}, with energy
\begin{linenomath*}
\begin{equation}\label{NR6}
\begin{aligned}
\psi_{\rm seq}^e={}&\exp\left(0.5I_1^\psi\right)-1
+0.5\left(\exp\left(I_2^\psi\right)-1\right)+0.1\left(I_3^\psi+I_4^\psi-4\mathrm{tr}\left({\bf D}\right)+6\right).
\end{aligned}
\end{equation}
\end{linenomath*}
The corresponding damage flow potential and loading function used in this example are
\begin{linenomath*}
\begin{equation}\label{NR8}
\begin{aligned}
g_{\rm seq}=2\det\left({\bf D}\right)\left({\bf y}:{\bf y}\right)+3\mathrm{tr}\left({\bf DyDy}\right),
\,\,\, f_{\rm seq}=0.1\left({\bf y}:{\bf y}\right)-r.
\end{aligned}
\end{equation}
\end{linenomath*}
%The integrity tensor and threshold variable are updated continuously without resetting between cycles. 
The energy training and damage initialization use only the first loading--unloading cycle at $0^\circ$. The subsequent training steps use the first five cycles, leaving $120^\circ$ and $150^\circ$ unseen. The flow-regularization weights are $\left(w_{\rm mag},w_{\rm dir},w_{\rm curv}\right)=\left(0.1,10,100\right)$.

\begin{figure}[!htbp]
    \centering
    \begin{adjustbox}{center}
        \includegraphics[width=1.0\textwidth]{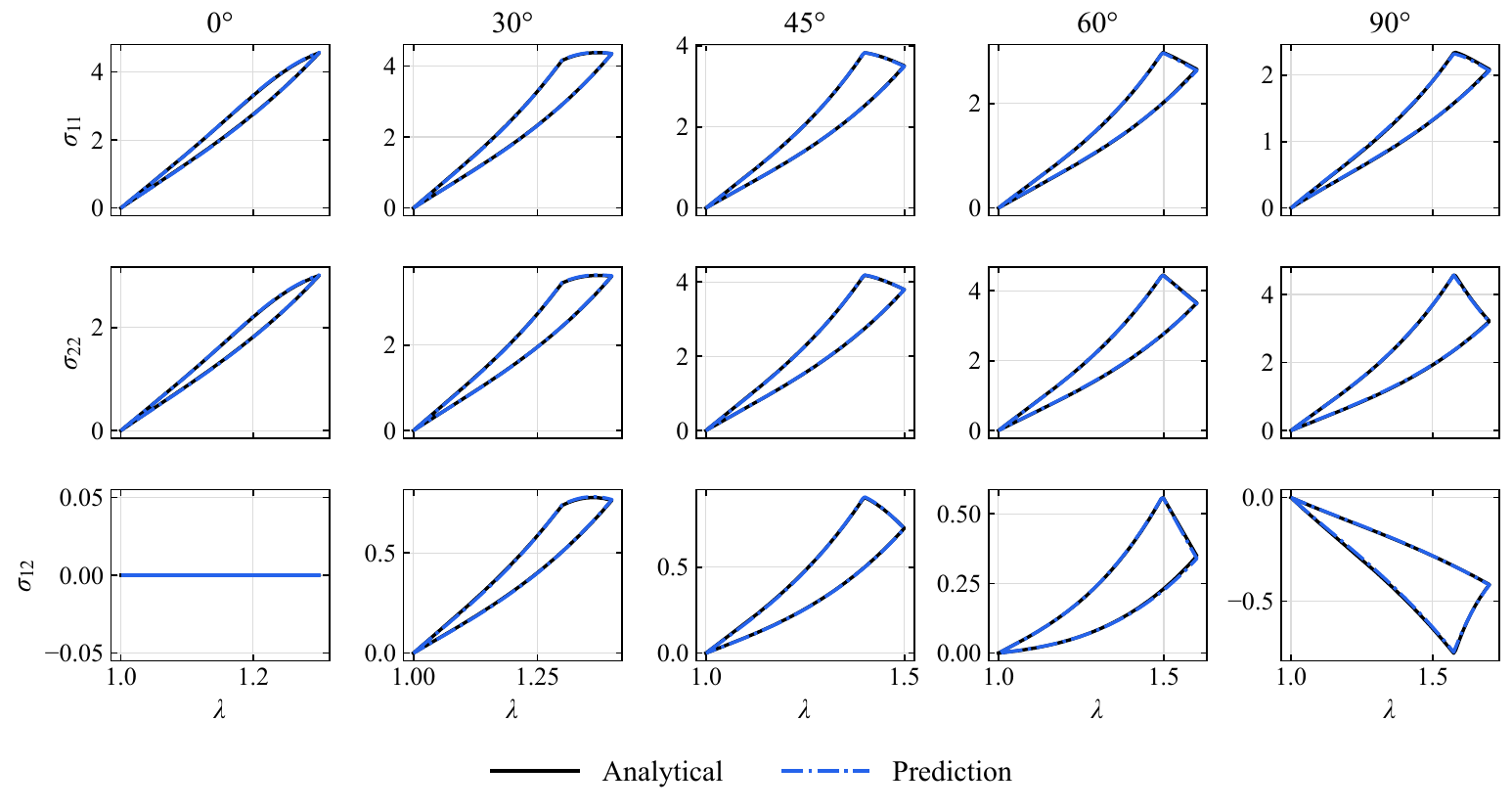}
    \end{adjustbox}
    \caption{Analytical and predicted Cauchy stress responses for the five loading cycles used in the training steps. The columns correspond to successive loading orientations, and the rows show the three planar stress components.}
    \label{fig:sequential_training}
\end{figure}

\begin{figure}[!htbp]
    \centering
    \begin{adjustbox}{center}
        \includegraphics[width=0.78\textwidth]{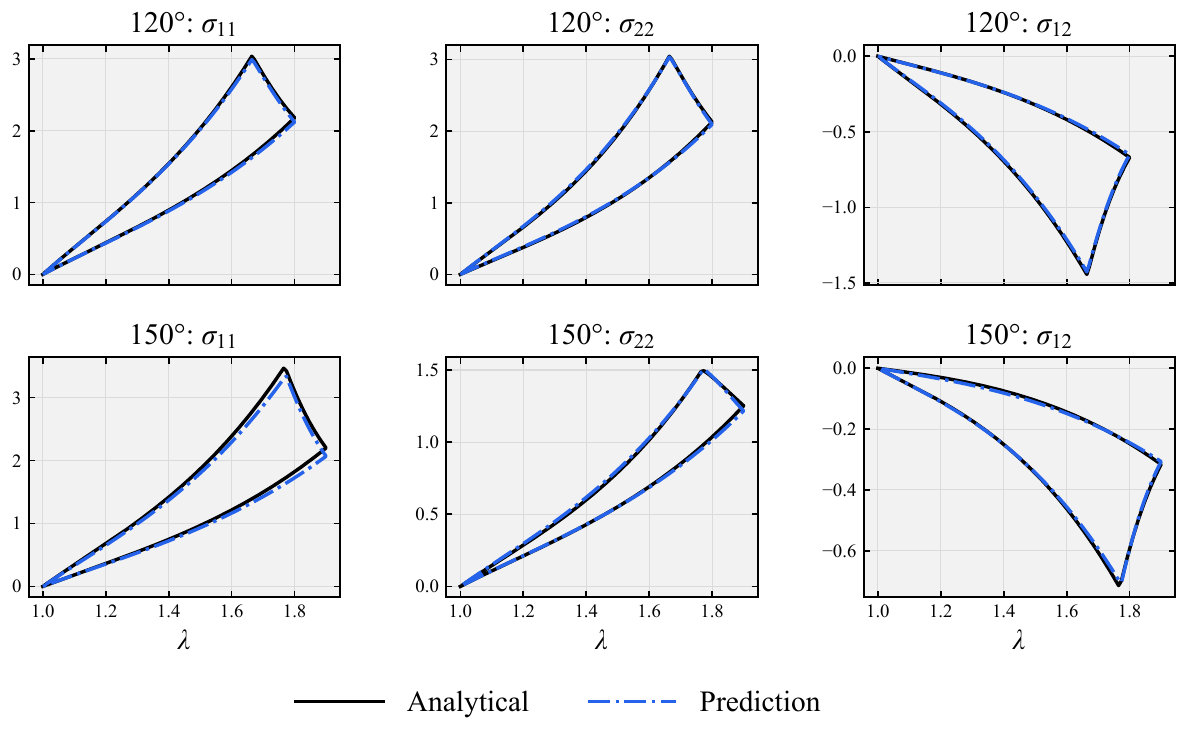}
    \end{adjustbox}
    \caption{Analytical and predicted Cauchy stress responses for the two loading orientations excluded from training. The internal state was carried over from the preceding training cycles.}
    \label{fig:sequential_prediction}
\end{figure}

The data-driven model can closely reproduce the analytical loading--unloading responses, including the changes in the signs and relative magnitudes of the stress components as the loading direction rotates, as shown in Fig. \ref{fig:sequential_training}. For the two unseen orientations in Fig. \ref{fig:sequential_prediction}, the predicted curves remain close to the analytical responses, with the largest deviation in $\sigma_{11}$ during the $150^\circ$ cycle.

\begin{figure}[!htbp]
    \centering
    \begin{adjustbox}{center}
        \includegraphics[width=1.0\textwidth]{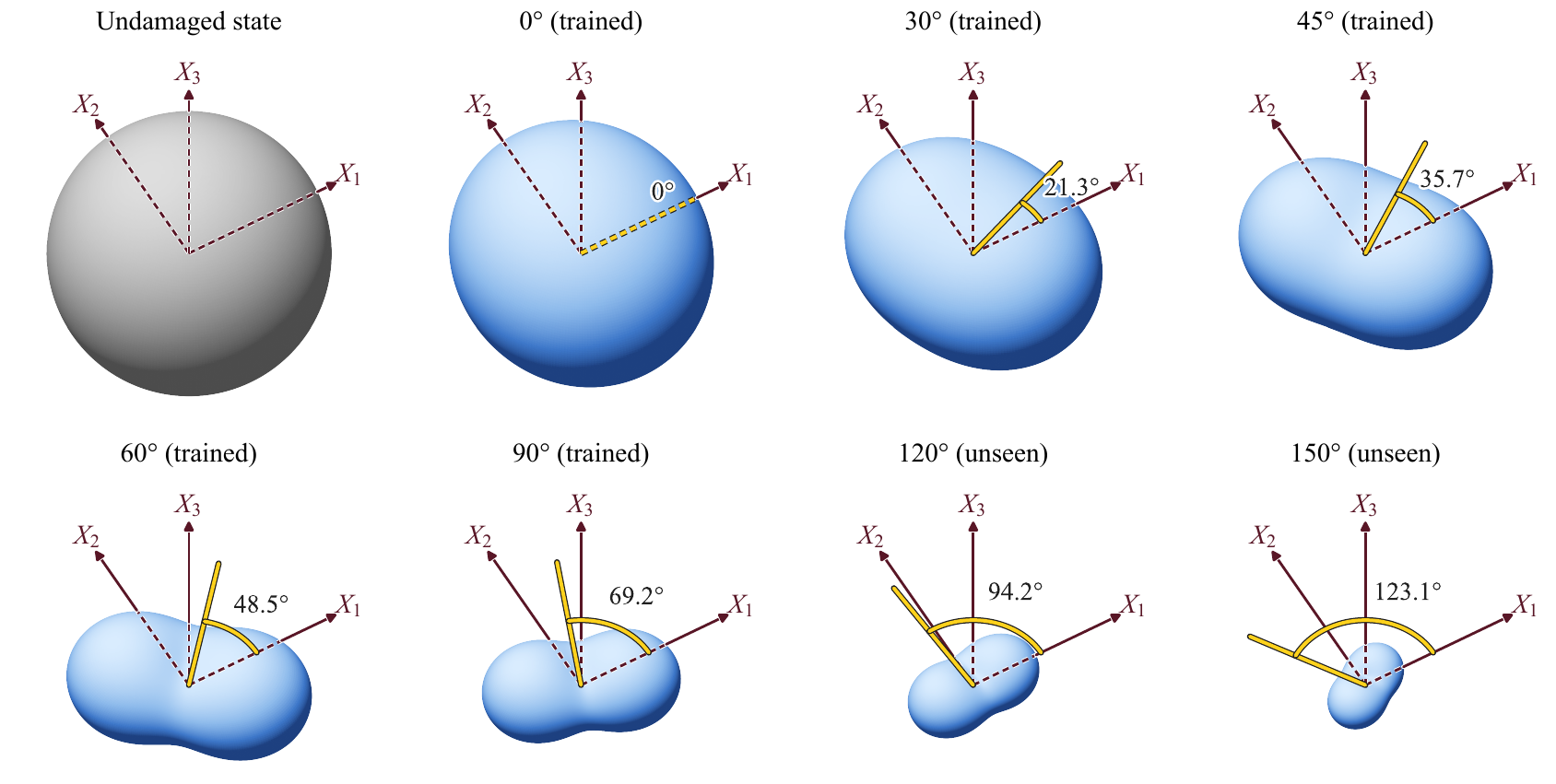}
    \end{adjustbox}
    \caption{Predicted damage integrity surfaces at the end of each loading cycle. The radius along each material direction $\mathbf n$ is $\mathbf n^T\mathbf D\mathbf n$. All panels use a fixed material coordinate system and a common scale. The gold line marks the direction of minimum in-plane integrity, and its angle is measured from $X_1$ in the $X_1$--$X_2$ plane.}
    \label{fig:sequential_directional_damage}
\end{figure}

The key outcome of this benchmark is to show, first, how the damage integrity surfaces shown in Fig. \ref{fig:sequential_directional_damage} contract over successive cycles, evidencing damage. But, more importantly, these integrity surfaces show that the principal axes of the integrity tensor in the proposed method are not fixed a priori and can rotate under complex loading paths, leading to evolving anisotropy as a function of loading history.

\begin{figure}[!htbp]
    \centering
    \begin{adjustbox}{center}
        \includegraphics[width=0.86\textwidth]{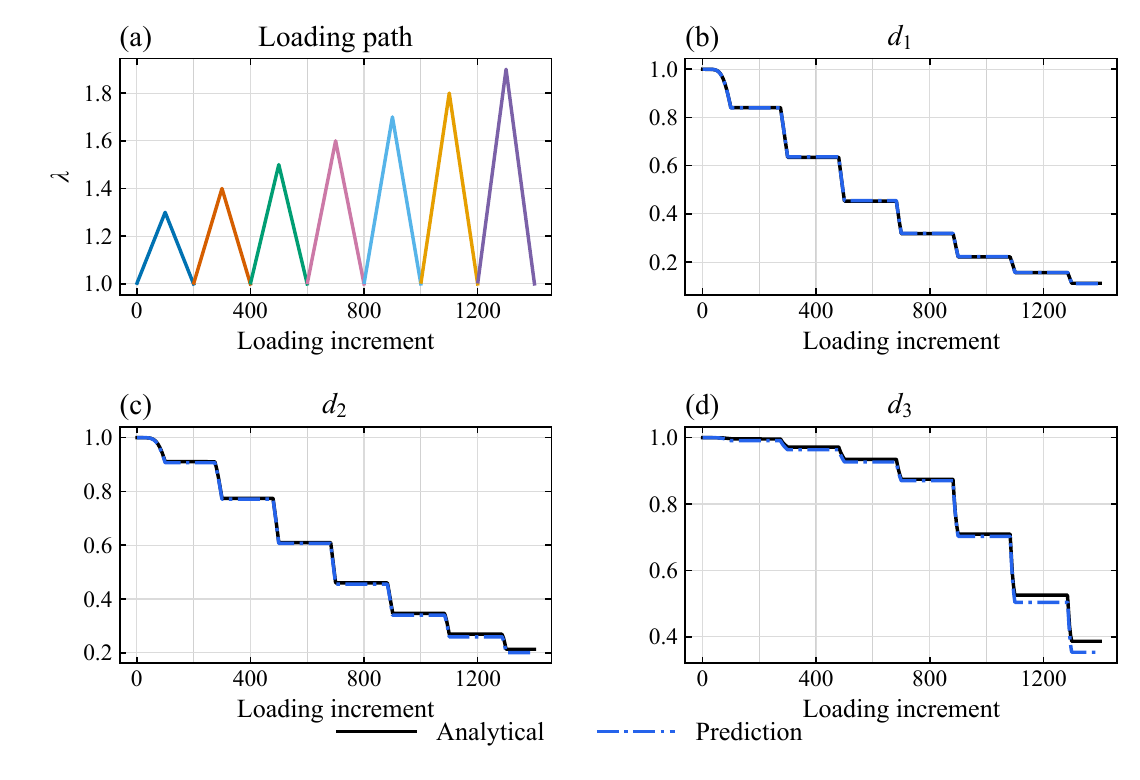}
    \end{adjustbox}
    \caption{(a) Imposed stretch $\lambda$, with colors indicating the seven loading cycles. Panels (b), (c), and (d) compare the analytical and predicted integrity eigenvalues $d_1$, $d_2$, and $d_3$, respectively, in ascending order. Vertical lines mark the cycle boundaries.}
    \label{fig:sequential_integrity}
\end{figure}

As shown in Fig. \ref{fig:sequential_integrity}, the integrity eigenvalues predicted by the trained model decrease only during active damage and remain constant during unloading. The predictions closely follow the analytical histories over the five training cycles as well as in the two unseen cycles. The largest visible deviation occurs in $d_3$, for which the model predicts a greater loss of integrity. Nevertheless, even in this case, the relative error is only 8.6\%.

\setlength{\textfloatsep}{6pt plus 2pt minus 2pt}
\setlength{\floatsep}{5pt plus 2pt minus 2pt}
\setlength{\intextsep}{6pt plus 2pt minus 2pt}
\setlength{\abovecaptionskip}{6pt plus 2pt minus 2pt}
\subsubsection{Loading-mode generalization}
A pertinent question, for both data-driven and closed form models, is related to the amount of data needed to train in order to increase model identifiability and thus generalization. In the next example, we test this question. Namely, we test how complementary loading histories help the data-driven model approximate a closed-form constitutive response. The analytical energy in this case has the six-invariant form in \eqref{DD0}, with
\begin{linenomath*}
\begin{equation}\label{NR9}
\begin{aligned}
\psi_1\left(q\right)&=0.225q+0.075\left(\exp\left(3q\right)-1\right),\\
\psi_2\left(q\right)&=0.225q+22.5\left(\exp\left(0.01q\right)-1\right),\\
\psi_3\left(q\right)&=0.020\left(q-3\right)+0.40\left(\exp\left(0.05\left(q-3\right)\right)-1\right),\\
\psi_4\left(q\right)&=0.0075\left(q-3\right)+0.625\left(\exp\left(0.012\left(q-3\right)\right)-1\right).
\end{aligned}
\end{equation}
\end{linenomath*}
Writing $h_{0,1},h_{0,2}$ and $h_{1,1},\ldots,h_{1,4}$ for the entries of \eqref{DD10}, the analytical damage flow potential is defined as
\begin{linenomath*}
\begin{equation}\label{NR10c}
\begin{aligned}
g_{\rm gen}={}&\det\left({\bf D}\right)\left(\left(1+2\left(3-\mathrm{tr}\left({\bf D}\right)\right)^2\right)h_{0,1}
+0.5h_{0,2}+0.1\left(h_{0,1}^2+h_{0,2}^2\right)\right)\\
&+\frac14\prod_{i<j}\left(10\left(d_i-d_j\right)\right)^4
\sum_{a=1}^4h_{1,a},\\
f_{\rm gen}={}&0.005\left({\bf y}:{\bf y}\right)^2-r,
\end{aligned}
\end{equation}
\end{linenomath*}
where $d_i$ are the integrity eigenvalues. Here we learn four models with our data-driven formulation, corresponding to four sets of data, $U$, $U+E$, $U+E+S$, and $U+E+P$, where $U$, $E$, $S$, and $P$ denote uniaxial, equibiaxial, simple shear, and planar loading, respectively. The deformation gradients to generate the data are
\begin{linenomath*}
\begin{equation}\label{NR11}
\begin{aligned}
{\bf F}_{U}\left(\lambda\right)&=\left[\begin{matrix}
\lambda&0&0\\
0&\lambda^{-1/2}&0\\
0&0&\lambda^{-1/2}
\end{matrix}\right],&
{\bf F}_{E}\left(\lambda\right)&=\left[\begin{matrix}
\lambda&0&0\\
0&\lambda&0\\
0&0&\lambda^{-2}
\end{matrix}\right],\\
{\bf F}_{P}\left(\lambda\right)&=\left[\begin{matrix}
\lambda&0&0\\
0&1&0\\
0&0&\lambda^{-1}
\end{matrix}\right],&
{\bf F}_{S}\left(\gamma_{\rm sh}\right)&=\left[\begin{matrix}
1&\gamma_{\rm sh}&0\\
0&1&0\\
0&0&1
\end{matrix}\right].
\end{aligned}
\end{equation}
\end{linenomath*}
Each history contains two loading--unloading cycles, with peaks $\left(1.525,1.75\right)$ for $U$, $\left(1.375,1.525\right)$ for $E$, $\left(1.825,2.20\right)$ for $P$, and $\left(1.35,1.65\right)$ for $S$. Each cycle consists of $100$ loading increments followed by $100$ unloading increments.  In this example the flow-regularization weights are $\left(w_{\rm mag},w_{\rm dir},w_{\rm curv}\right)=\left(10,1000,10000\right)$.

\begin{figure}[!htbp]
    \centering
    \begin{adjustbox}{center}
        \includegraphics[width=1.0\textwidth]{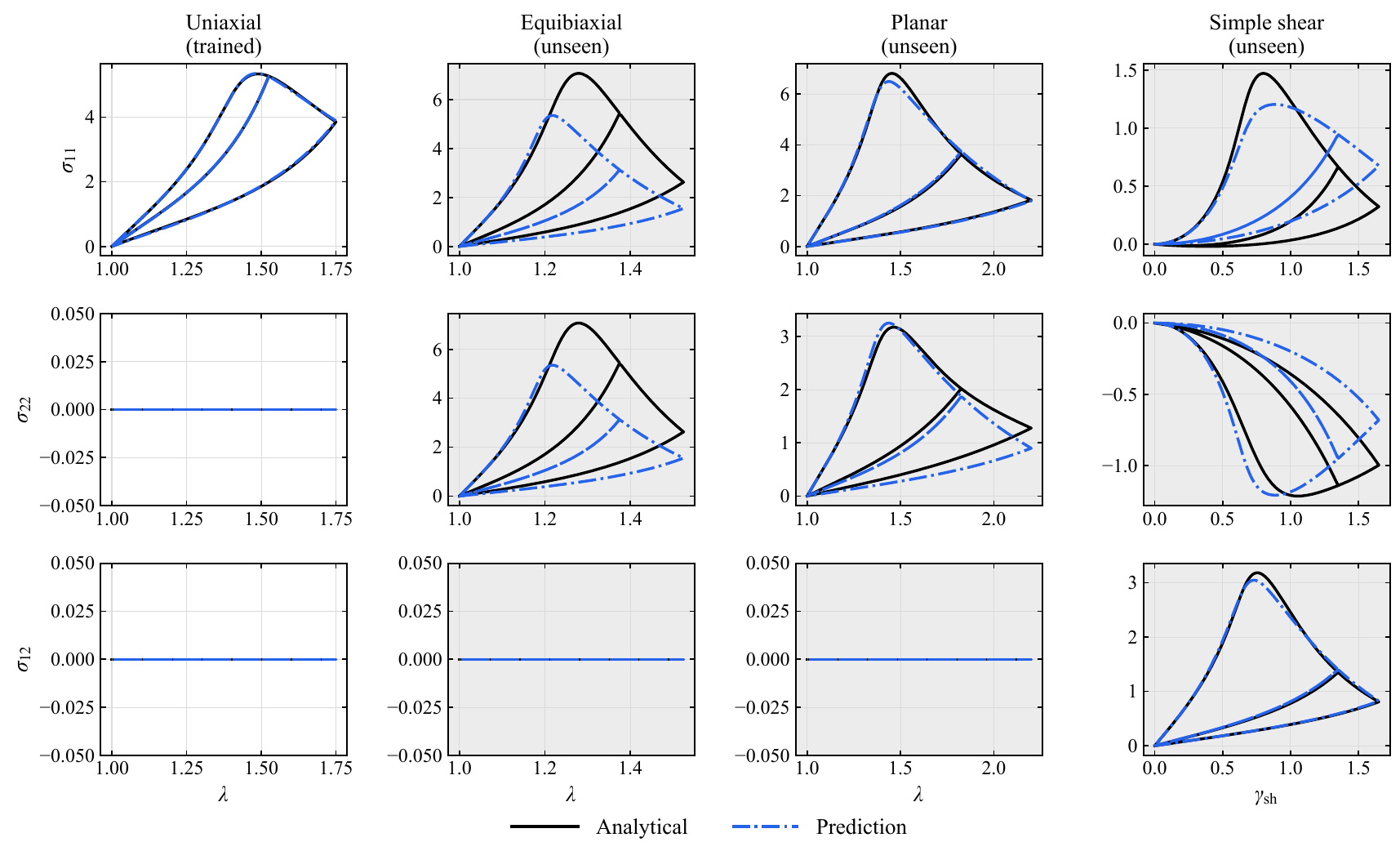}
    \end{adjustbox}
    \caption{Analytical and predicted Cauchy stresses for the $U$-learned model. Columns identify trained (white background) and unseen (grey background) loading modes; rows show $\sigma_{11}$, $\sigma_{22}$, and $\sigma_{12}$.}
    \label{fig:ident_U}
\end{figure}

\begin{figure}[!htbp]
    \centering
    \begin{adjustbox}{center}
        \includegraphics[width=1.0\textwidth]{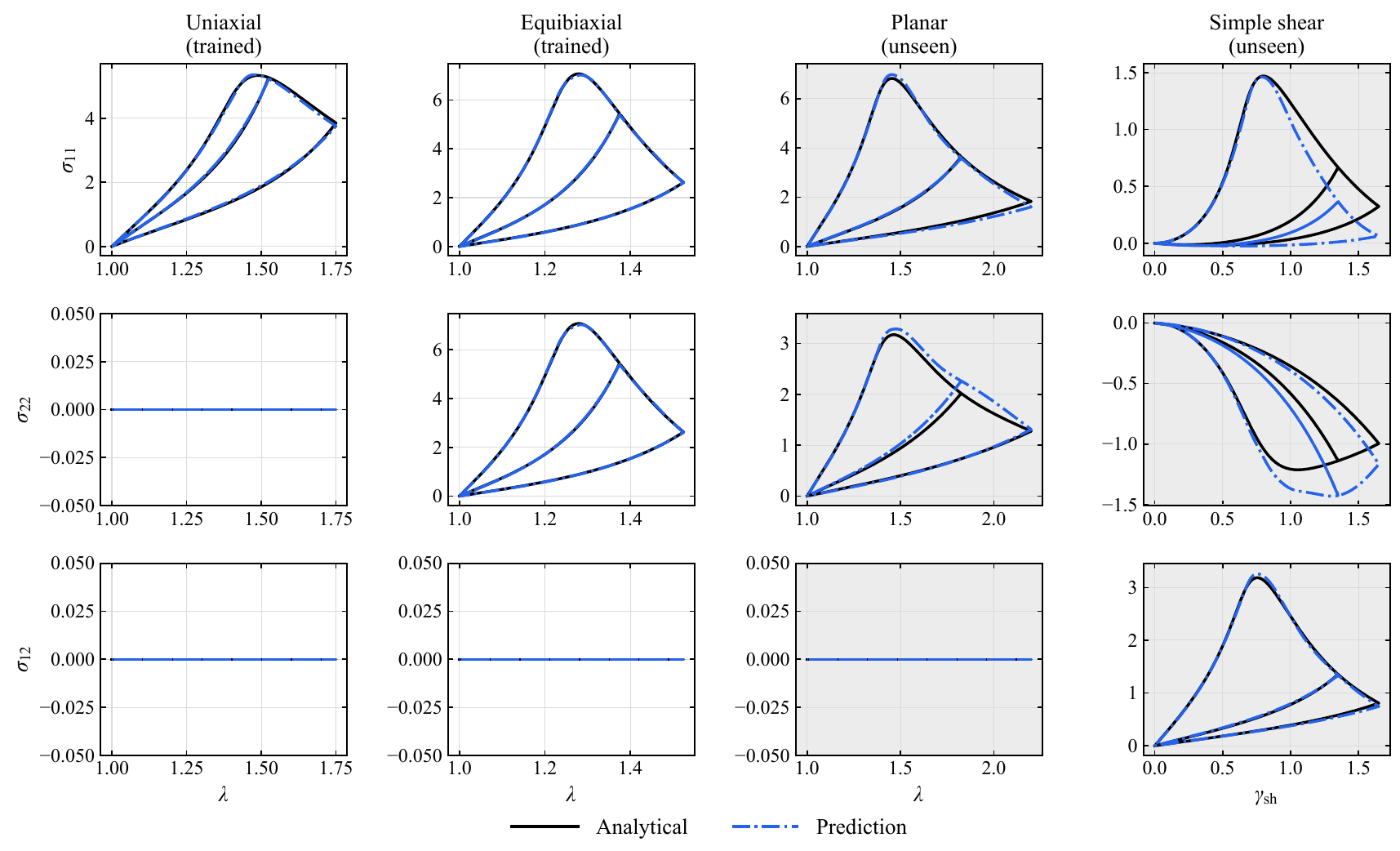}
    \end{adjustbox}
    \caption{Analytical and predicted Cauchy stresses for the $U+E$-learned model. Columns identify trained (white background) and unseen (grey background) loading modes; rows show $\sigma_{11}$, $\sigma_{22}$, and $\sigma_{12}$.}
    \label{fig:ident_UE}
\end{figure}

\begin{figure}[!htbp]
    \centering
    \begin{adjustbox}{center}
        \includegraphics[width=1.0\textwidth]{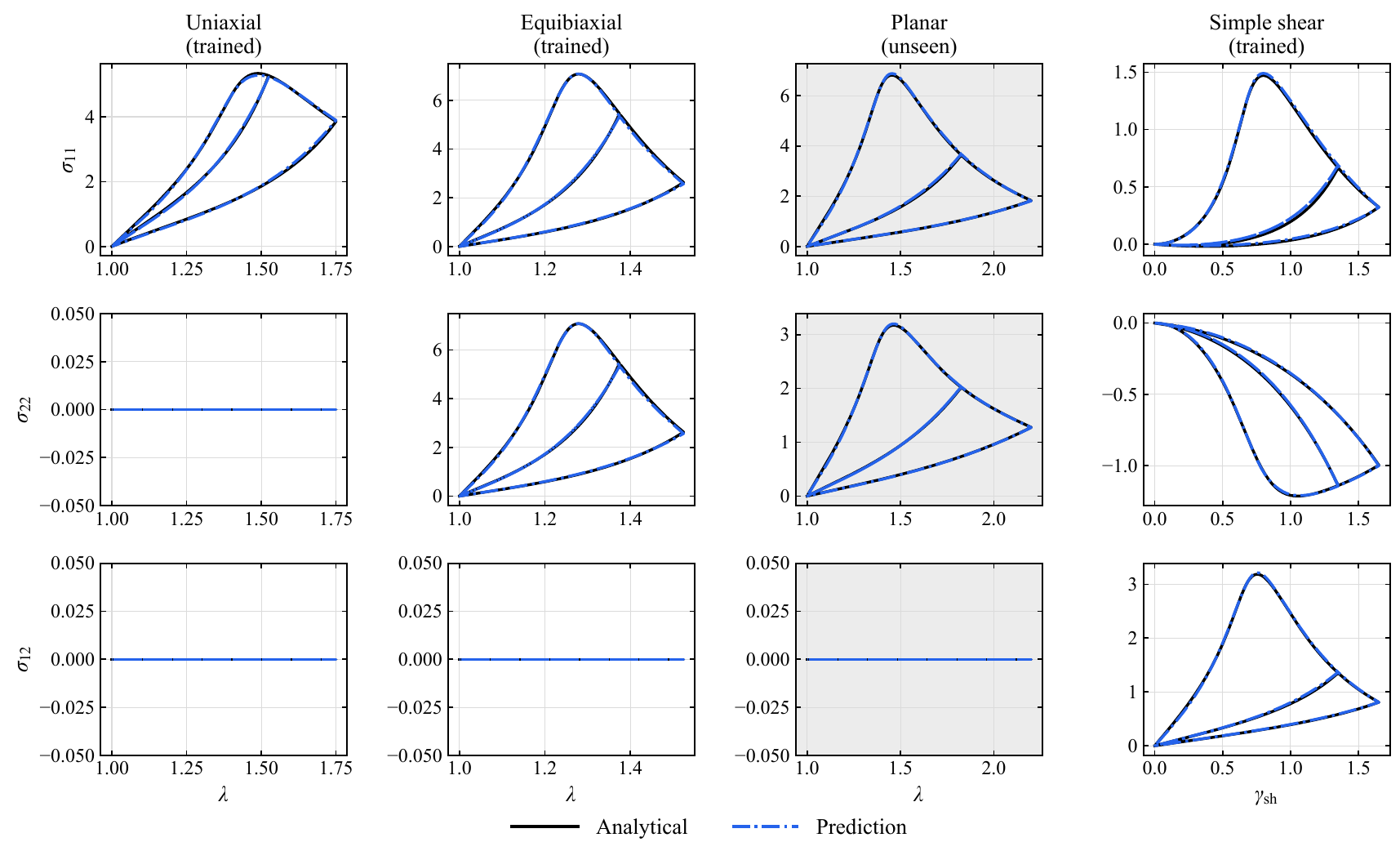}
    \end{adjustbox}
    \caption{Analytical and predicted Cauchy stresses for the $U+E+S$-learned model. Columns identify trained (white background) and unseen (grey background) loading modes; rows show $\sigma_{11}$, $\sigma_{22}$, and $\sigma_{12}$.}
    \label{fig:ident_UES}
\end{figure}

\begin{figure}[!htbp]
    \centering
    \begin{adjustbox}{center}
        \includegraphics[width=1.0\textwidth]{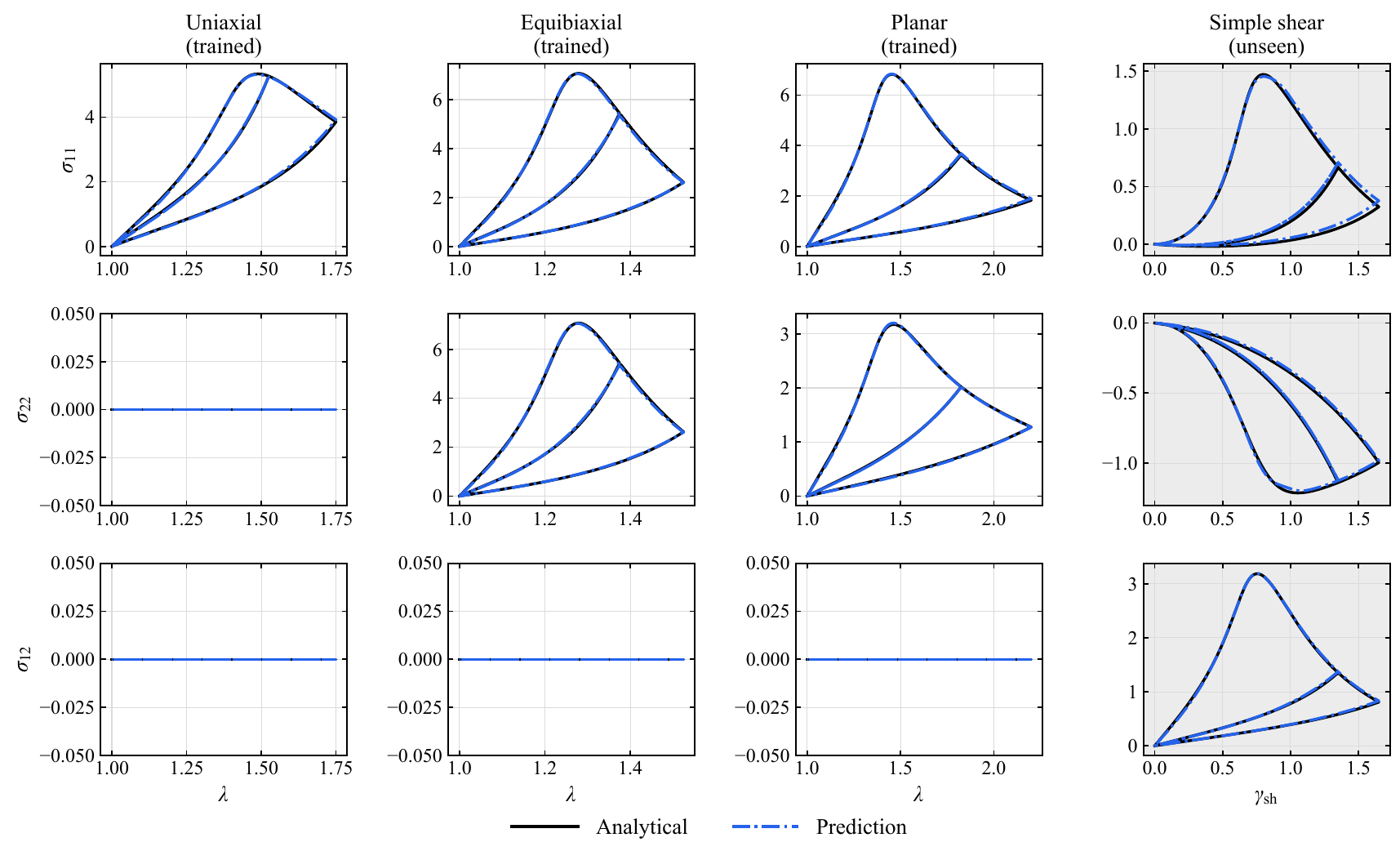}
    \end{adjustbox}
    \caption{Analytical and predicted Cauchy stresses for the $U+E+P$-learned model. Columns identify trained (white background) and unseen (grey background) loading modes; rows show $\sigma_{11}$, $\sigma_{22}$, and $\sigma_{12}$.}
    \label{fig:ident_UEP}
\end{figure}

Figs. \ref{fig:ident_U}--\ref{fig:ident_UEP} compare the four learned models on all the loading modes. To make it clear what data was used for training versus data for testing, gray backgrounds are used to mark the  modes unseen by a given model. 

While the canonical modes of uniaxial, planar, equibiaxial tension and simple shear are essential benchmarks due to their prevalence in experimental testing of materials, further mode generalization was investigated by evaluating the learned models on a set of $400$ histories consisting of $50$ realizations from each of eight deformation families. The eight deformation families can be all described using the isochoric form

\begin{linenomath*}
\begin{equation}\label{NR12}
\begin{aligned}
{\bf F}\left(\lambda_1,\lambda_2,\gamma_{\rm sh}\right)
=\left[\begin{matrix}
\lambda_1&\gamma_{\rm sh}&0\\
0&\lambda_2&0\\
0&0&\left(\lambda_1\lambda_2\right)^{-1}
\end{matrix}\right].
\end{aligned}
\end{equation}
\end{linenomath*}
The uniaxial, planar, equibiaxial, and simple-shear families follow from the corresponding specializations of \eqref{NR12}. The other four families use unequal biaxial stretches, unequal biaxial stretches with shear, planar deformation with shear, and equibiaxial deformation with shear. For each loading history, the relative Cauchy stress error is defined as
\begin{linenomath*}
\begin{equation}\label{NR:stress_error}
\begin{aligned}
e_{\sigma}
=100\left(
\frac{\displaystyle\sum_n\sum_{i\leq j}
\left(\sigma_{ij,n}^{\rm pred}-\sigma_{ij,n}^{\rm ref}\right)^2}
{\displaystyle\sum_n\sum_{ i\leq j}
\left(\sigma_{ij,n}^{\rm ref}\right)^2}
\right)^{1/2},
\end{aligned}
\end{equation}
\end{linenomath*}
where $n$ runs over all increments of both loading--unloading cycles. The superscripts ${\rm pred}$ and ${\rm ref}$ denote the predicted and analytical Cauchy stresses, respectively. The sums include only the independent stress components whose analytical histories are not identically zero. A complete split of the eight families is detailed in Table \ref{NR12b}. Also, the loading parameters for all $400$ loading--unloading histories are provided in the supplementary CSV file.

\begin{table}[!htbp]
\centering
\caption{Sampling ranges for the eight loading families.}
\label{NR12b}
\renewcommand{\arraystretch}{1.40}
\begin{tabular}{ll}
\hline
\textbf{Loading family} & \textbf{Sampled range} \\
\hline
Uniaxial & $1.60\leq\lambda_{1,\max}\leq1.90$ \\
Equibiaxial & $1.40\leq\lambda_{1,\max}\leq1.62$ \\
Planar & $1.85\leq\lambda_{1,\max}\leq2.35$ \\
Simple shear & $1.35\leq\gamma_{\rm sh,\max}\leq1.85$ \\
Unequal biaxial &
$1.45\leq\lambda_{1,\max}\leq1.85,\,\,\,0.35\leq\eta\leq0.65$ \\
Unequal biaxial + shear &
$1.35\leq\lambda_{1,\max}\leq1.70,\,\,\,0.35\leq\eta\leq0.65,$ \\
& $1.00\leq\gamma_{\rm sh,\max}\leq1.60$ \\
Planar + shear &
$1.60\leq\lambda_{1,\max}\leq2.10,\,\,\,1.00\leq\gamma_{\rm sh,\max}\leq1.60$ \\
Equibiaxial + shear &
$1.25\leq\lambda_{1,\max}\leq1.50,\,\,\,1.00\leq\gamma_{\rm sh,\max}\leq1.60$ \\
\hline
\end{tabular}
\par\smallskip
\begin{minipage}{0.58\textwidth}
\small
Both cycles start and end at $\mathbf F=\mathbf I$. The tabulated maxima refer to the second cycle.
For each history, we sample a single factor $\rho\in[0.70,0.85]$. The first-cycle peaks are $1+\rho\left(\lambda_{i,\max}-1\right)$ for each prescribed stretch $\lambda_i$ and $\rho\,\gamma_{\rm sh,\max}$ for shear.
For unequal biaxial loading with or without shear, $\lambda_2-1=\eta\left(\lambda_1-1\right)$ throughout both cycles.
\end{minipage}
\end{table}

\begin{figure}[h!]
    \centering
    \begin{adjustbox}{center}
        \includegraphics[width=1.0\textwidth]{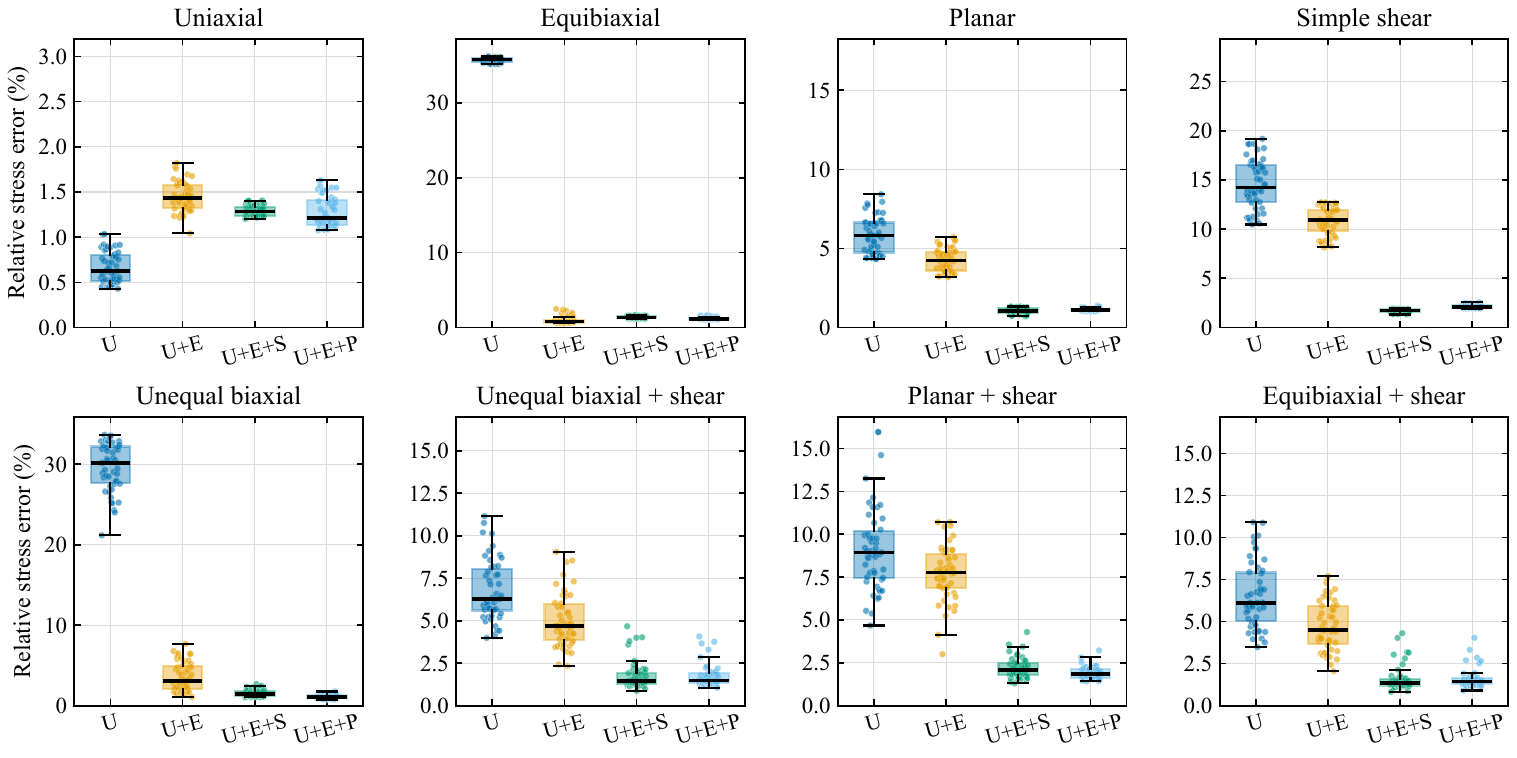}
    \end{adjustbox}
    \caption{Relative Cauchy stress errors by deformation family for $U$, $U+E$, $U+E+S$, and $U+E+P$ learned models. Each family contains $50$ shared histories. Points show individual errors and boxes summarize their distributions.}
    \label{fig:generalization}
\end{figure}
\begin{figure}[!htbp]
    \centering
    \begin{adjustbox}{center}
        \includegraphics[width=0.64\textwidth]{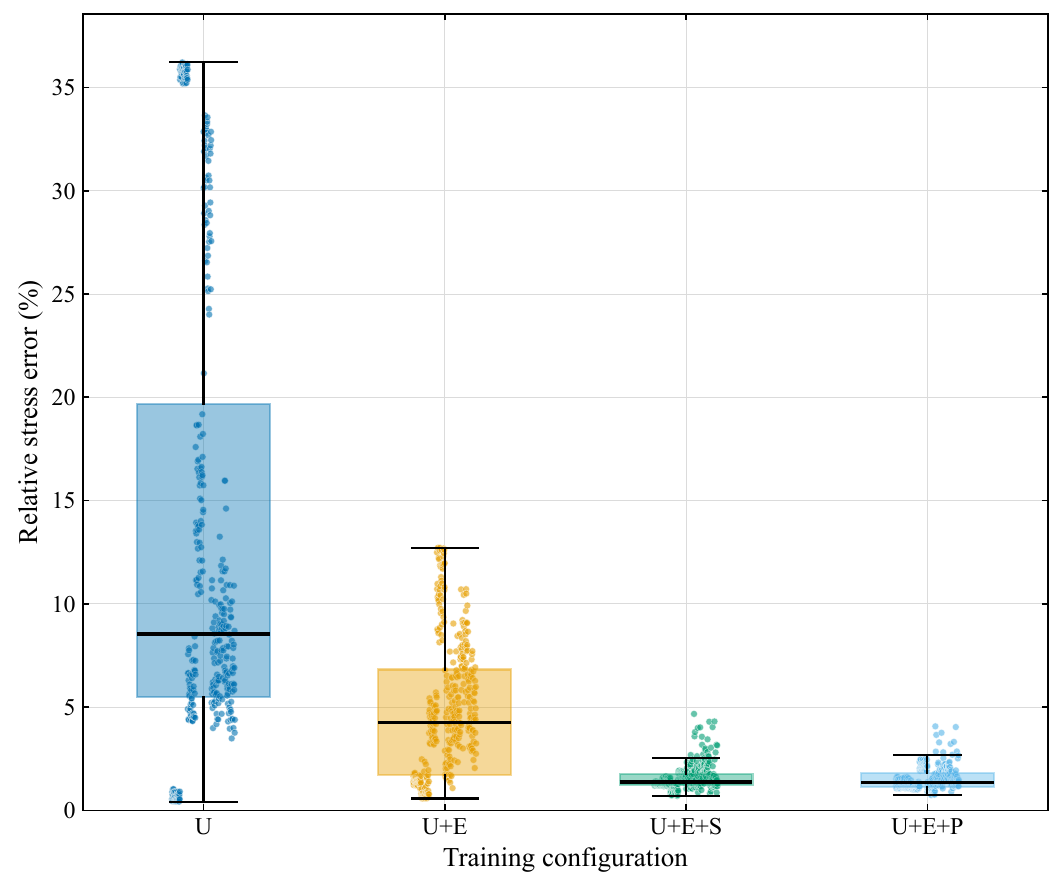}
    \end{adjustbox}
    \caption{Overall relative Cauchy stress error distributions over the same $400$ histories.}
    \label{fig:generalization_statistics}
\end{figure}

As can be seen in Fig. \ref{fig:generalization}, the median error across the various deformation families is sensitive with respect to the type of data used to learn the models. Not surprisingly, the $U$-learned model, i.e. the model learned on uniaxial tension alone, shows the largest median errors when evaluated across the 400 samples of the eight deformation families except the uniaxial family. In other words, the $U$-learned model is only reliable under uniaxial deformations and not other modes of deformation. Increasing model training from one to two modes, e.g. the $U+E$-learned model, results in a model that is reliable under uniaxial, equibiaxial, and unequal biaxial loading families, but remains inaccurate for deformation families involving shear.  The $U+E+S$- and $U+E+P$-learned models are the ones that best generalize to all eight deformation families used for testing. Fig. \ref{fig:generalization_statistics} summarizes this result by reporting the median error across all families for the four trained models. This result indicates that, when experimentally characterizing a material, either  $U+E+S$ or $U+E+P$ data would allow reliable training of our proposed tensorial damage framework. 
\begin{figure}[!htbp]
    \centering
    \begin{adjustbox}{center}
        \includegraphics[width=1.0\textwidth]{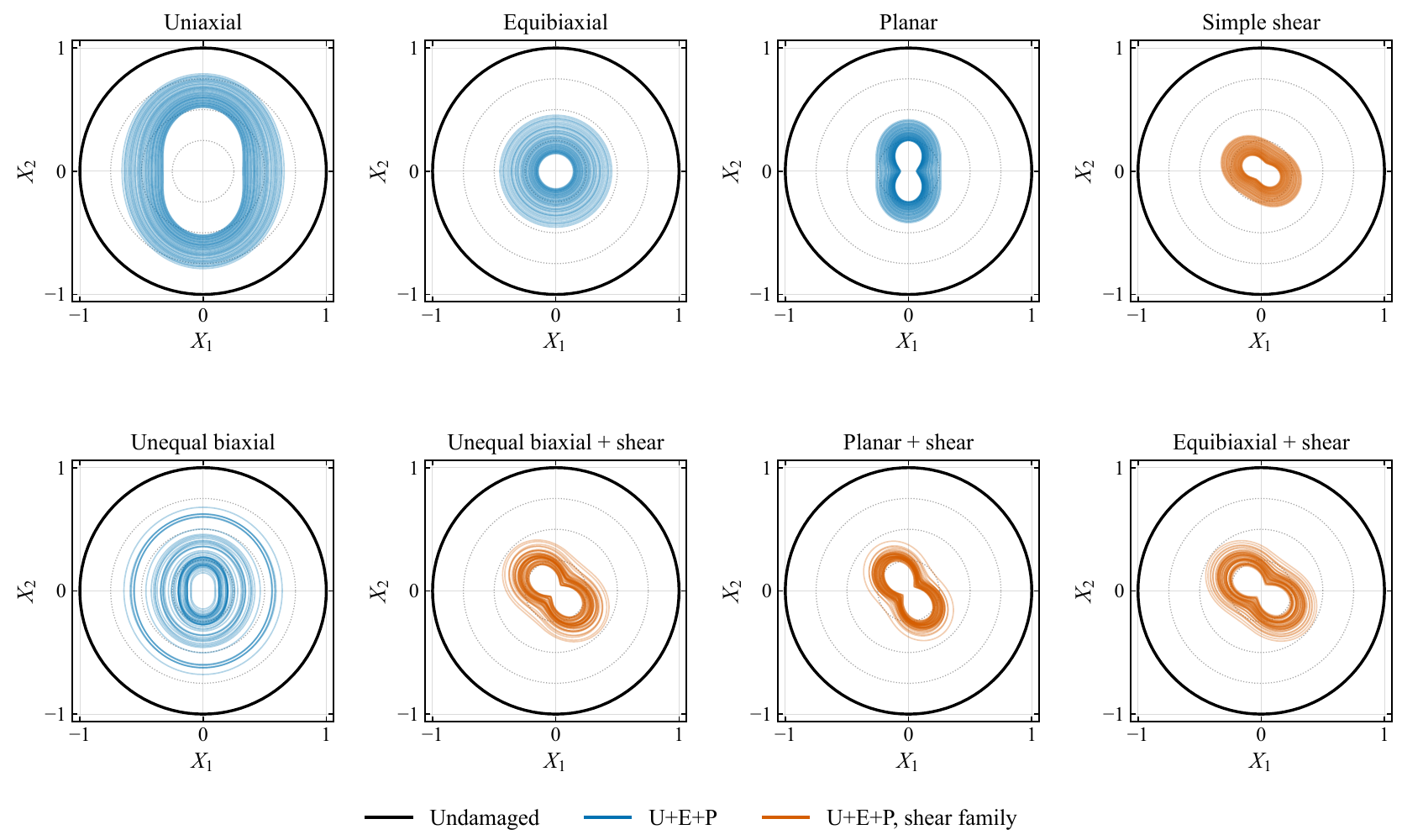}
    \end{adjustbox}
    \caption{Final in-plane directional integrity predicted by the $U+E+P$ model for the eight deformation families, with $50$ histories per panel. For each in-plane unit direction ${\bf n}$, the distance from the origin is ${\bf n}\cdot\left({\bf D}{\bf n}\right)$. The black unit circle marks the virgin state.}
    \label{fig:generalization_directional_damage}
\end{figure}
Fig. \ref{fig:generalization_directional_damage} shows the final in-plane directional integrity of the $U+E+P$ model over the same histories. The stretch-only families produce contours aligned with the material axes, while the shear-containing families produce rotated contours. Their different sizes show the variation of final integrity across the sampled amplitudes. From this figure, it is apparent that the new model exhibits no preferred direction of damage accumulation and that damage accumulation depends on the loading history. This figure also helps clarify why the three modes of deformation should be part of the training in order to fully specify the model.
\FloatBarrier
\subsection{Double-network hydrogel experimental data}
\begin{figure}[!tp]
    \centering
    \begin{adjustbox}{center}
        \includegraphics[width=0.835\textwidth]{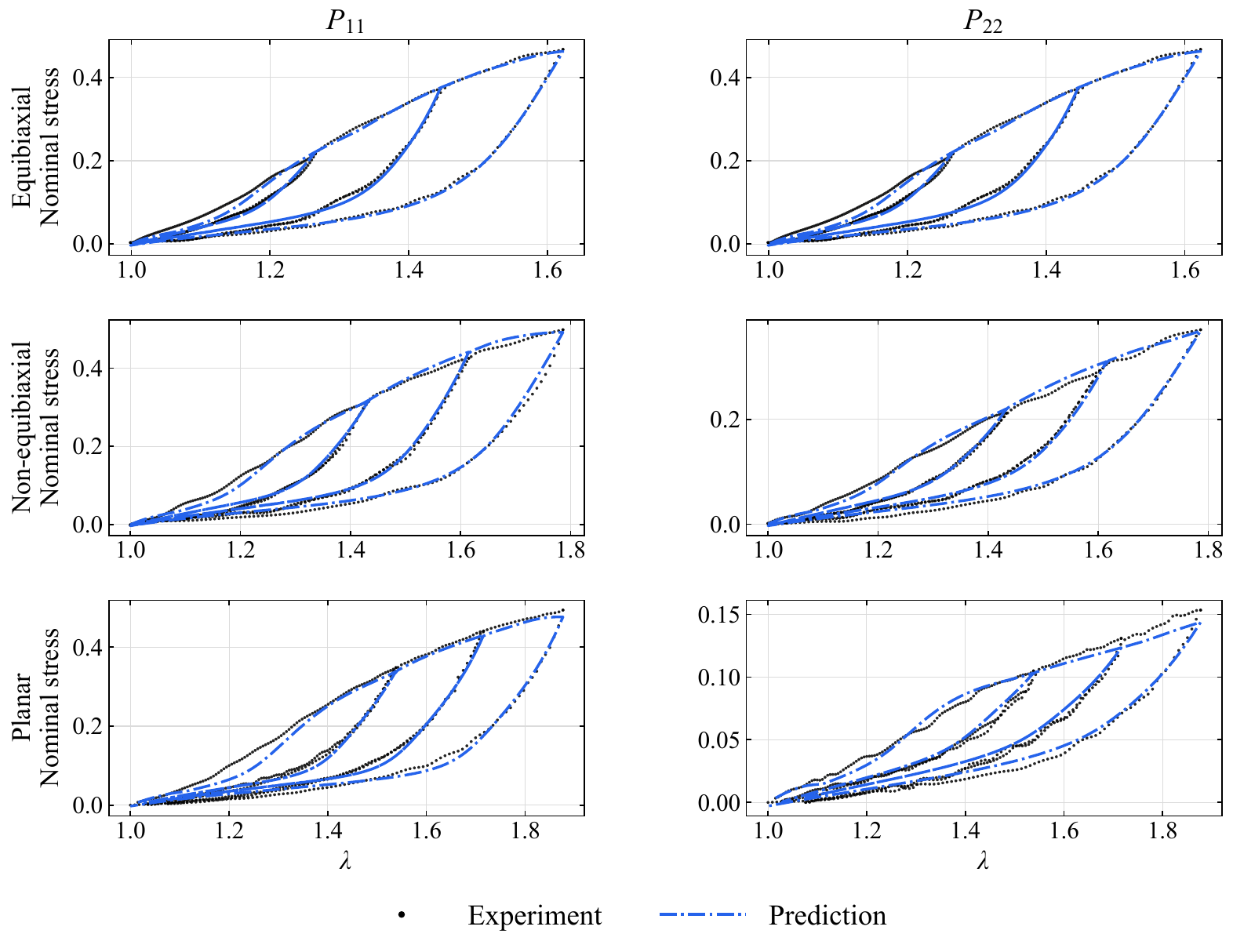}
    \end{adjustbox}
    \caption{Measured and predicted first Piola--Kirchhoff stress responses (MPa) for equibiaxial, non-equibiaxial, and planar loading. The rows correspond to the three loading modes, and the columns show the two measured stress components.}
    \label{fig:experimental_stress}
\end{figure}

\begin{figure}[h!]
    \centering
    \begin{adjustbox}{center}
        \includegraphics[width=0.719\textwidth]{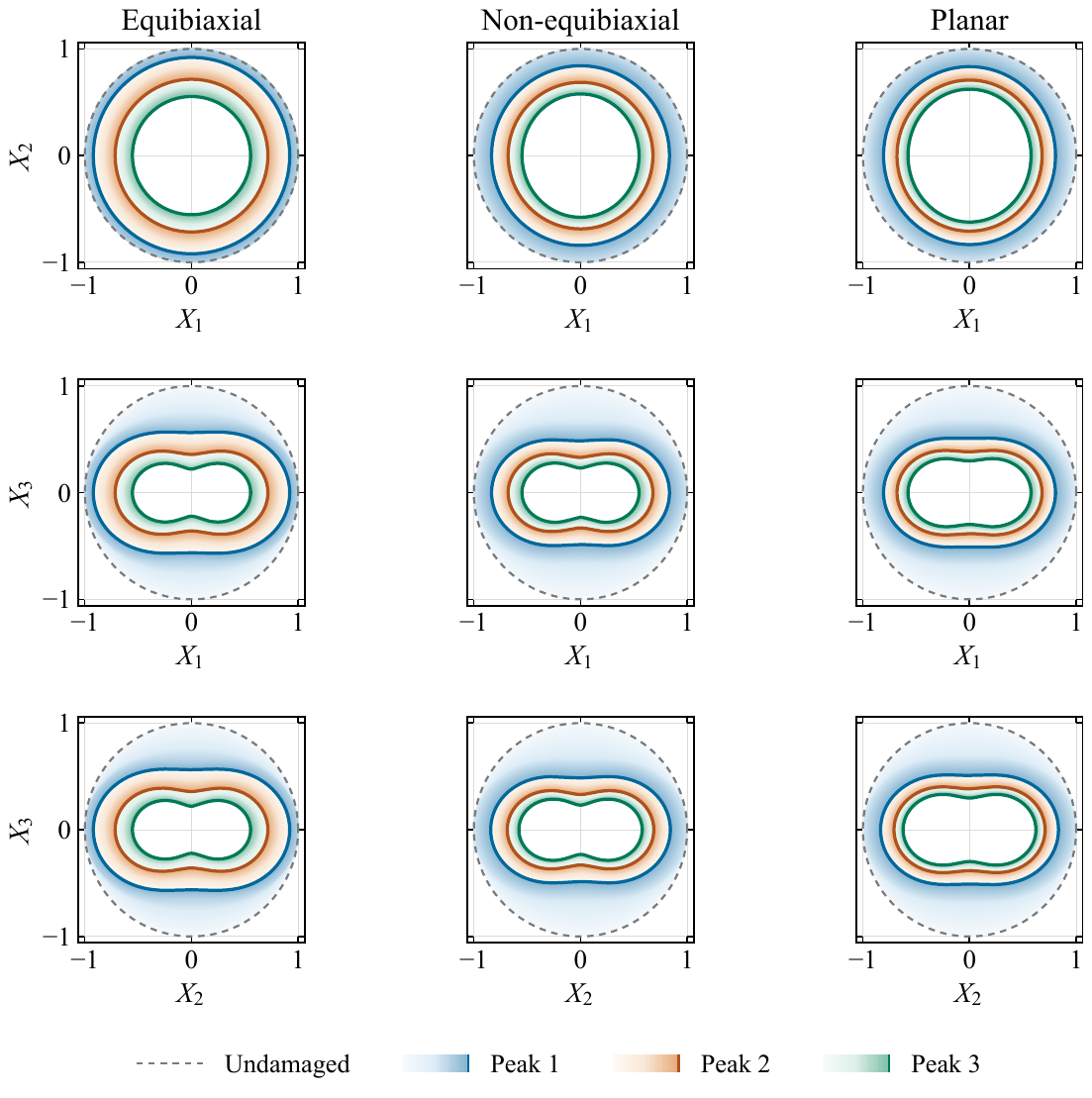}
    \end{adjustbox}
    \caption{Predicted directional integrity for the hydrogel tests. From top to bottom, the rows show the $X_1$--$X_2$, $X_1$--$X_3$, and $X_2$--$X_3$ sections. The radius is $\mathbf n^T\mathbf D\mathbf n$, and the dashed unit circle marks the undamaged state. Each shaded band darkens toward the contour at the corresponding loading peak.}
    \label{fig:experimental_internal}
\end{figure}

Next, the model is applied to the double-network hydrogel experimental data reported in Ref. \cite{mai2018distinctive}. The stress-strain data for three modes of experiments have been used in the training.  The measured axial stretch defines the deformation gradients
\begin{linenomath*}
\begin{equation}\label{NR13}
\begin{aligned}
{\bf F}_{\rm equi}\left(\lambda\right)
=\left[\begin{matrix}
\lambda&0&0\\
0&\lambda&0\\
0&0&\lambda^{-2}
\end{matrix}\right],\,\,\,
{\bf F}_{\rm non\text{-}equi}\left(\lambda\right)
=\left[\begin{matrix}
\lambda&0&0\\
0&\frac{1+\lambda}{2}&0\\
0&0&\frac{2}{\lambda\left(1+\lambda\right)}
\end{matrix}\right],\,\,\,
{\bf F}_{\rm planar}\left(\lambda\right)
=\left[\begin{matrix}
\lambda&0&0\\
0&1&0\\
0&0&\lambda^{-1}
\end{matrix}\right].
\end{aligned}
\end{equation}
\end{linenomath*}
The dataset contains equibiaxial, non-equibiaxial, and planar cyclic tests, which, as analyzed in the previous example, are needed to properly train the model. The flow-regularization weights are $\left(w_{\rm mag},w_{\rm dir},w_{\rm curv}\right)=\left(0.1,10,1\right)$ for this case. Fig. \ref{fig:experimental_stress} compares the tensorial data-driven predictions with the six measured stress--stretch responses. Fig. \ref{fig:experimental_internal} shows the corresponding directional integrity in the three coordinate planes, where the different shades illustrate the progressive degradation of the integrity tensor.

As can be seen,  there is good agreement between the experimental data and model predictions in all three loading modes. The model captures the separation between successive loading--unloading cycles. The predicted contours contract over successive peaks and remain nearly circular in the $X_1$--$X_2$ plane. In both sections through the thickness, the contraction is greatest along $X_3$. The shaded regions trace the predicted reduction in directional integrity from the undamaged state to the first loading peak and between successive peaks.  These results demonstrate the flexibility of the new method in capturing damage-induced anisotropy observed in the experimental data while respecting physical constraints.

\section{FEM implementation}\label{sec:nonlocal_fem}
In this section, we use the hydrogel model learned in the preceding verification example within a finite element simulation framework. To avoid mesh dependence associated with damage localization, we use a gradient-enhanced damage method building on our previous work \cite{wilkinson2026differentiable}. We apply the framework to a three-dimensional notched plate subjected to displacement boundary conditions. The nonuniform deformation around the notches leads to a nonuniform damage field, as shown in the results.

\subsection{Gradient-enhanced mixed FEM}
Since damage is modeled as a second-order tensor in this study, we consider two nonlocal damage variables to implement the gradient-enhanced formulation, following a framework described in Ref. \cite{vanderVelden2025anisotropic}. In particular, we introduce two nonlocal fields, $\phi_v$ and $\phi_d$, accounting for the volumetric and deviatoric parts of damage, respectively. The corresponding local variables are then defined as follows:
\begin{linenomath*}
\begin{equation}\label{FE:measures}
\begin{aligned}
&q_v=1-\frac{1}{3}\operatorname{tr}\left(\mathbf D\right),\\
&q_d=\operatorname{dev}\left(\mathbf D\right):\operatorname{dev}\left(\mathbf D\right).
\end{aligned}
\end{equation}
\end{linenomath*}
Each measure is coupled to its nonlocal field through a quadratic penalty of modulus $H_i$, while $A_i$ weights the gradient of that field in the reference configuration. We retain the incompressibility term of \eqref{DD0}, written as $-p\left(J-1\right)$ with $p=-p_{\mathrm{pr}}$, and add the nonlocal contributions
\begin{linenomath*}
\begin{equation}\label{FE:energy}
\begin{aligned}
\psi=\psi^e\left(\mathbf C,\mathbf D\right)
+\sum_{i=v,d}\left(\frac{H_i}{2}\left(q_i-\phi_i\right)^2
+\frac{A_i}{2}|\nabla_{\mathbf X}\phi_i|^2\right).
\end{aligned}
\end{equation}
\end{linenomath*}
The corresponding force conjugate to the integrity tensor now includes the non-local coupling,
\begin{linenomath*}
\begin{equation}\label{FE:force}
\begin{aligned}
\mathbf y=-\frac{\partial\psi}{\partial\mathbf D}
=-\frac{\partial\psi^e}{\partial\mathbf D}
+\frac{H_v}{3}\left(q_v-\phi_v\right)\mathbf I
-2H_d\left(q_d-\phi_d\right)\operatorname{dev}\left(\mathbf D\right).
\end{aligned}
\end{equation}
\end{linenomath*}

For the notched-plate problem considered below, body forces are absent and the prescribed tractions are zero. Hence, the weak balances follow by requiring the first variation of the constrained energy with respect to the displacement, pressure, and two nonlocal fields to vanish at fixed $\mathbf D$
\begin{linenomath*}
\begin{equation}\label{FE:stationarity}
\begin{aligned}
\delta\int_{\mathcal B^0}\psi\,\mathrm dV=0,
\end{aligned}
\end{equation}
\end{linenomath*}
leading to
\begin{linenomath*}
\begin{equation}\label{FE:mixed}
\begin{aligned}
&\int_{\mathcal B^0}\mathbf P:\nabla_{\mathbf X}\delta\mathbf u\,\mathrm dV=0,\\
&\int_{\mathcal B^0}\delta p\,\left(J-1\right)\,\mathrm dV=0,\\
&\int_{\mathcal B^0}\left(H_v\left(\phi_v-q_v\right)\,\delta\phi_v
+A_v\nabla_{\mathbf X}\phi_v\cdot\nabla_{\mathbf X}\delta\phi_v\right)\,\mathrm dV=0,\\
&\int_{\mathcal B^0}\left(H_d\left(\phi_d-q_d\right)\,\delta\phi_d
+A_d\nabla_{\mathbf X}\phi_d\cdot\nabla_{\mathbf X}\delta\phi_d\right)\,\mathrm dV=0.
\end{aligned}
\end{equation}
\end{linenomath*}
Here $\delta\mathbf u$, $\delta p$, $\delta\phi_v$, and $\delta\phi_d$ are the corresponding admissible test functions. The first two rows of \eqref{FE:mixed} express mechanical equilibrium and incompressibility, while the last two govern the volumetric and deviatoric nonlocal fields.

The strong form of the mechanical balance and the incompressibility constraint is
\begin{subequations}\label{FE:strong}
\begin{linenomath*}
\begin{equation}\label{FE:strong_mechanical}
\begin{aligned}
&\operatorname{Div}_{\mathbf X} \mathbf P=\mathbf 0,\\
&J=1
\,\,\,\text{in }\mathcal B^0.
\end{aligned}
\end{equation}
\end{linenomath*}
Similarly, with $\mathbf N$ denoting the outward reference normal, the nonlocal damage fields satisfy strong form
\begin{linenomath*}
\begin{equation}\label{FE:strong_nonlocal}
\begin{aligned}
&H_v\left(\phi_v-q_v\right)-A_v\Delta_{\mathbf X}\phi_v=0 &&\text{in }\mathcal B^0,\\
&A_v\nabla_{\mathbf X}\phi_v\cdot\mathbf N=0 &&\text{on }\partial\mathcal B^0,\\
&H_d\left(\phi_d-q_d\right)-A_d\Delta_{\mathbf X}\phi_d=0 &&\text{in }\mathcal B^0,\\
&A_d\nabla_{\mathbf X}\phi_d\cdot\mathbf N=0 &&\text{on }\partial\mathcal B^0.
\end{aligned}
\end{equation}
\end{linenomath*}
\end{subequations}

We discretize \eqref{FE:mixed} in JAX-FEM \cite{xue2023jaxfem} with triquadratic displacement and trilinear pressure ($Q_2/Q_1$), and use trilinear interpolation for both nonlocal fields. This mixed interpolation enforces $J=1$ in the pressure test space. At each global Newton iteration, we evaluate the trial force \eqref{FE:force} at each integration point using the current $\mathbf F$, $\phi_v$, and $\phi_d$ and the integrity $\mathbf D_n$ from the preceding increment. If $f(\mathbf{y}_{n+1}^{\mathrm{tr}},r_n)\leq 0$, the integrity and threshold retain their previous values. Otherwise, a local Newton--Raphson iteration solves the backward-Euler equations \eqref{ND10-BE} for $\mathbf D_{n+1}$ and $\Delta\gamma_{n+1}$.
The resulting integrity determines both the stress in the mechanical balance and the local sources $q_v$ and $q_d$ in the nonlocal balances.

\FloatBarrier
\subsection{Notched plate in tension}
The specimen is adapted from the notched plate in Ref. \cite{wilkinson2026differentiable}. The plate measures $200\times100\times4$ mm and has two offset notches on opposite sides. The left end is fixed axially, and the prescribed axial displacement at the right end is increased to $50$ mm. Two points at the left end restrain transverse rigid-body motion. The nonlocal coefficients are $H_v=0.04$ MPa, $H_d=40$ MPa, $A_v=4$ MPa\,mm$^2$, and $A_d=5$ MPa\,mm$^2$. The load step is $0.25$ mm for all three mesh configurations. 

\begin{figure}[h!]
    \centering
    \begin{adjustbox}{center}
        \includegraphics[width=1.0\textwidth]{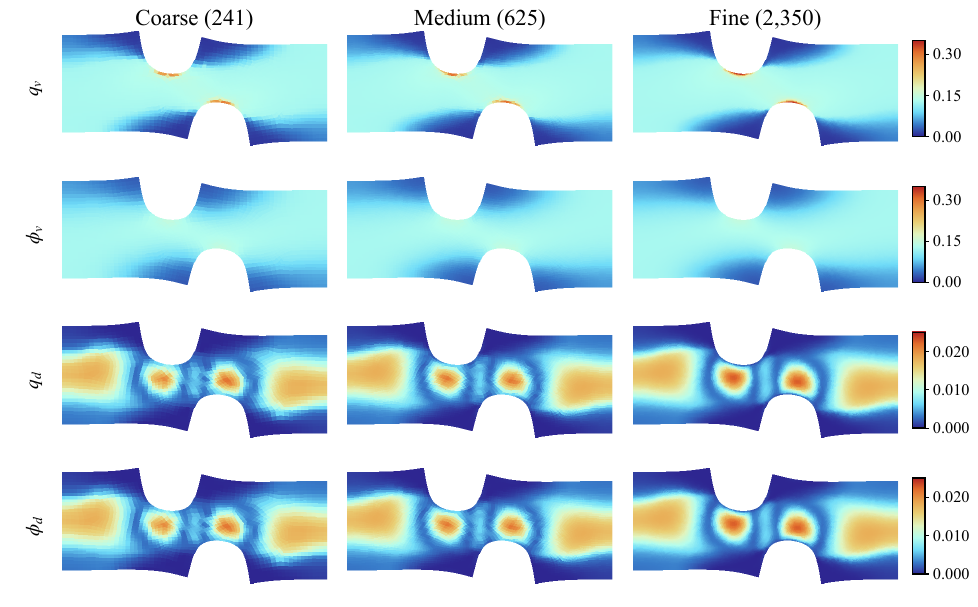}
    \end{adjustbox}
    \caption{Local mean damage $q_v$, nonlocal mean damage $\phi_v$, local deviatoric damage $q_d$, and nonlocal deviatoric damage $\phi_d$ on the deformed midplane at $50$ mm (element counts in parentheses).}
    \label{fig:fem_nonlocal_fields}
\end{figure}

\begin{figure}[h!]
    \centering
    \begin{adjustbox}{center}
        \includegraphics[width=1.0\textwidth]{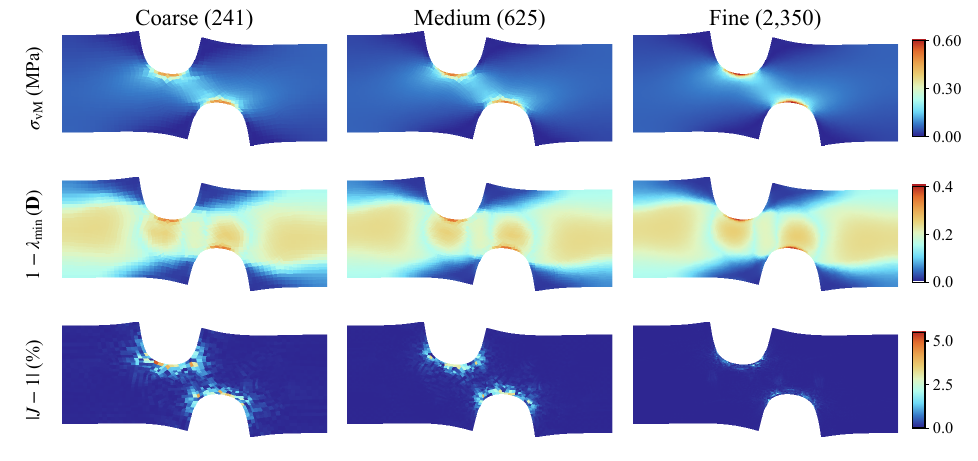}
    \end{adjustbox}
    \caption{Von Mises Cauchy stress $\sigma_{\mathrm{vM}}$ (MPa), maximum principal damage $1-\lambda_{\min}\left(\mathbf D\right)$, and local volume error $|J-1|$ (in percent) on the deformed midplane at $50$ mm.}
    \label{fig:fem_stress_damage_volume}
\end{figure}

Fig. \ref{fig:fem_nonlocal_fields} compares the two local measures with their nonlocal counterparts at $50$ mm. The local and nonlocal variables exhibit smooth distributions across the plate consistently for the coarse, medium, and fine meshes. At $50$ mm, no appreciable mesh-dependent damage localization is observed across the three meshes for the selected regularization weights.

Fig. \ref{fig:fem_stress_damage_volume} shows the von Mises stress, the damage corresponding to the minimum integrity eigenvalue, and the satisfaction of the incompressibility constraint for the coarse, medium, and fine meshes. The three meshes show similar spatial patterns, indicating a fairly good  convergence with respect to mesh. The largest deviations from incompressibility occur near the notches, where their extent decreases with refinement. The maximum $|J-1|$ decreases from $5.1\%$ on the coarse mesh to $3.7\%$ on the medium mesh and $1.8\%$ on the fine mesh. In summary, this example shows that the proposed data-driven tensorial damage framework, because it satisfies the desired mathematical and thermodynamical requirements almost entirely by design, is suitable for deployment in large scale finite element simulations, which is the goal for any practical constitutive model.

%\FloatBarrier
\section{Concluding remarks}\label{conclusion}
In this work, we proposed a tensorial  data-driven constitutive framework for modeling damage-induced anisotropy in initially isotropic materials at finite strains. The Helmholtz free energy depends on a second-order integrity tensor, allowing the stress response to account for the magnitude and orientation of damage accumulated during the loading history. To ensure polyconvexity and convexity with respect to the integrity tensor, a set of mixed invariants satisfying these conditions a priori is selected as input arguments of monotone ICNNs.  The evolution of the integrity tensor is governed by a non-associative scheme in which a loading function determines when damage develops and a separate flow potential defines the tensorial damage flow.  We represent this potential in terms of  two monotone PICNNs acting on modified mixed invariants of the integrity tensor and its conjugate force. Since the potential is convex in the force and attains a minimum at zero force, it ensures non-negative dissipation. Furthermore, the structure of the modified invariants combined with the monotonicity of the PICNNs guarantees that the gradient of the flow potential with respect to the conjugate force is negative semidefinite, resulting in non-increasing integrity along every fixed material direction.  

The constitutive functions are learned from stress histories in two stages.  Decoupled training first approximates the Helmholtz free energy and latent integrity histories while imposing some of the constraints through penalty terms. The resulting integrity increments are then used to initialize the loading function and damage flow potential. During initialization, the integrity evolution is approximated using the explicit linearized update. Both functions are subsequently trained against the stress data using the same update, while the free energy remains fixed except for a trainable positive scale factor. Finally, coupled training jointly refines all three functions, initially using the explicit linearized update and subsequently switching to the fully implicit backward-Euler update. 

Several examples were presented to highlight the characteristics of the proposed framework.  The pseudo-elastic shear example suggests that the model can capture stress responses generated by constitutive laws outside the class represented by the proposed framework,  demonstrating its expressiveness while adhering to the physical constraints.  Furthermore, we considered sequential biaxial loading as an example of a complex loading path along which the integrity surface shrinks and rotates as different directions accumulate more damage. Part of the data was excluded from training to assess the predictive capability of the model for unseen loading paths.  The results confirm  that the principal axes of the integrity tensor are not fixed a priori in the new data-driven model and can rotate under complex loading paths. For the two loading cases excluded from training, the predicted stresses also closely follow the analytical responses, demonstrating the ability of the model to generalize to unseen loading orientations, provided that sufficient training data are available.

A more comprehensive loading-mode generalization study further shows how the information supplied during training affects predictions under other deformations. The model trained on uniaxial data alone gives small errors for other uniaxial histories but generalizes poorly to other loading modes. Including equibiaxial data brings both in-plane normal stresses into close agreement with the analytical equibiaxial curves and reduces errors for unseen unequal biaxial histories, but remains inaccurate under shear.  Adding either simple-shear or planar data reduces these deviations and improves predictions for histories that combine stretch and shear, resulting in a narrower overall stress-error distribution. The two three-mode configurations perform similarly overall, with $U+E+P$ giving the lowest median error. 

We furthermore tested the performance of the proposed method in capturing the behavior of a double-network hydrogel. The model accurately captures cyclic softening in both measured in-plane stress components under equibiaxial, non-equibiaxial, and planar loading. 

As an application, we used the same hydrogel model in a mixed finite element formulation with two nonlocal scalar fields associated with the mean and deviatoric damage measures. At $50$ mm applied displacement, the von Mises stress is concentrated at the notch roots, and elevated principal damage extends into the surrounding material. The nonlocal mean damage spreads the sharp local peaks over a wider region. The local and nonlocal deviatoric fields show similar distributions, including two regions of elevated damage in the ligament. These spatial features persist across all three meshes, with no sign of localization, providing support to the suitability of the data-driven gradient-enhanced model for finite element simulations. 

Overall, the results show that the proposed framework can capture damage-induced anisotropy under different loading histories without prescribing the functional forms of the constitutive equations. The framework accounts for the evolution of both the magnitude and principal directions of damage while satisfying the physical and mathematical constraints considered in this work. The finite element example also demonstrates the applicability of the learned constitutive model to problems involving nonuniform deformation and damage.

\appendix
\section{Convexity and polyconvexity of the mixed invariants}\label{app:convexity_proofs}
We first consider convexity with respect to the integrity tensor. Let the fixed positive definite tensor ${\bf K}$ equal either ${\bf C}$ or ${\bf C}^{-1}$, and define
\begin{linenomath*}
\begin{equation}\label{app:mixed_family}
\begin{aligned}
\mathcal{J}_k\left({\bf D};{\bf K}\right)=\mathrm{tr}\left(\left({\bf K}{\bf D}\right)^k\right),
\,\,\, k=1,2,3.
\end{aligned}
\end{equation}
\end{linenomath*}
The function $\mathcal{J}_1$ is affine in ${\bf D}$. For the remaining orders, let ${\bf D}_{\varepsilon}={\bf D}+\varepsilon{\bf H}$ with ${\bf H}={\bf H}^{T}$ and introduce ${\bf A}={\bf K}^{1/2}{\bf D}{\bf K}^{1/2}\succeq{\bf 0}$ and ${\bf B}={\bf K}^{1/2}{\bf H}{\bf K}^{1/2}$. The second variations are
\begin{linenomath*}
\begin{equation}\label{app:second_variations}
\begin{aligned}
\left.\frac{d^2}{d\varepsilon^2}\mathcal{J}_2\left({\bf D}_{\varepsilon};{\bf K}\right)\right|_{\varepsilon=0}
&=2\mathrm{tr}\left({\bf B}^2\right)=2\|{\bf B}\|_{F}^{2}\geq0,\\
\left.\frac{d^2}{d\varepsilon^2}\mathcal{J}_3\left({\bf D}_{\varepsilon};{\bf K}\right)\right|_{\varepsilon=0}
&=6\mathrm{tr}\left({\bf A}{\bf B}^2\right)=6\mathrm{tr}\left({\bf B}{\bf A}{\bf B}\right)\geq0.
\end{aligned}
\end{equation}
\end{linenomath*}
The last inequality follows from ${\bf A}\succeq{\bf 0}$ because ${\bf v}^{T}{\bf B}{\bf A}{\bf B}{\bf v}=\left({\bf B}{\bf v}\right)^{T}{\bf A}\left({\bf B}{\bf v}\right)\geq0$. Therefore, taking ${\bf K}={\bf C}$ or ${\bf K}={\bf C}^{-1}$ proves that $\mathrm{tr}\left(\left({\bf C}{\bf D}\right)^k\right)$ and $\mathrm{tr}\left(\left({\bf C}^{-1}{\bf D}\right)^k\right)$ are convex with respect to ${\bf D}$ over the positive semidefinite cone for $k=1,2,3$.

For a matrix ${\bf A}$ with singular values $s_i\left({\bf A}\right)$, the Schatten $p$-norm is defined as $\|{\bf A}\|_{S_p}=\left(\sum_{i=1}^{3}s_i\left({\bf A}\right)^p\right)^{1/p}$ \cite{bhatia1997matrix}. Using this norm, the forward family satisfies
\begin{linenomath*}
\begin{equation}\label{app:forward_polyconvexity}
\begin{aligned}
\mathrm{tr}\left(\left({\bf C}{\bf D}\right)^k\right)=\left\|{\bf F}{\bf D}^{1/2}\right\|_{S_{2k}}^{2k}.
\end{aligned}
\end{equation}
\end{linenomath*}
Under incompressibility, $\operatorname{cof}{\bf F}={\bf F}^{-T}$. Hence, ${\bf C}^{-1}=\left(\operatorname{cof}{\bf F}\right)^{T}\left(\operatorname{cof}{\bf F}\right)$, and the inverse family satisfies
\begin{linenomath*}
\begin{equation}\label{app:inverse_polyconvexity}
\begin{aligned}
\mathrm{tr}\left(\left({\bf C}^{-1}{\bf D}\right)^k\right)=\left\|\left(\operatorname{cof}{\bf F}\right){\bf D}^{1/2}\right\|_{S_{2k}}^{2k}.
\end{aligned}
\end{equation}
\end{linenomath*}
For fixed ${\bf D}$, the maps ${\bf F}\mapsto{\bf F}{\bf D}^{1/2}$ and $\operatorname{cof}{\bf F}\mapsto\left(\operatorname{cof}{\bf F}\right){\bf D}^{1/2}$ are linear in their respective arguments. Since ${\bf A}\mapsto\|{\bf A}\|_{S_{2k}}^{2k}$ is convex, $\mathrm{tr}\left(\left({\bf C}{\bf D}\right)^k\right)$ is convex in ${\bf F}$ and $\mathrm{tr}\left(\left({\bf C}^{-1}{\bf D}\right)^k\right)$ is convex in $\operatorname{cof}{\bf F}$ treated as an independent argument. Both families therefore admit a convex representation in the polyconvex arguments $\left({\bf F},\operatorname{cof}{\bf F},J\right)$.

The shifted first-order arguments in \eqref{D7} differ from $\mathrm{tr}\left({\bf C}{\bf D}\right)$ and $\mathrm{tr}\left({\bf C}^{-1}{\bf D}\right)$ only by the affine term $-\mathrm{tr}\left({\bf D}\right)$, while the remaining arguments are the quadratic and cubic members of the two families. Composition with the convex non-decreasing scalar functions $\psi_i$ preserves these properties. The normalization term $\beta\,\,\,\mathrm{tr}\left({\bf D}\right)+\psi_0$ is affine in ${\bf D}$, and the incompressibility term in \eqref{DD0} is affine in $J$. Consequently, the Helmholtz free energy in \eqref{DD0} is convex with respect to ${\bf D}$ for fixed deformation and polyconvex with respect to ${\bf F}$ for each fixed admissible ${\bf D}$.

\section{Convexity and irreversibility of the modified damage flow potential}\label{app:flow_convexity_irreversibility}
The following statements hold for fixed admissible ${\bf D}\succ{\bf0}$, with extension to ${\bf D}\succeq{\bf0}$ for the boundary identities. Both PICNN branches used in the proposed framework are continuously differentiable, convex, and non-decreasing in their force-dependent inputs, and their dependence on ${\bf x}_D$ is unrestricted.

First, we note that ${\bf Y}_{-}$ is a nonlinear function of ${\bf Y}$, and thus the convexity of the squared Frobenius norm alone does not establish the convexity of $\|{\bf Y}_{-}\|_F^2$ with respect to ${\bf Y}$. To establish this property, we use the fact that the pointwise supremum of a family of affine functions is convex \cite{boyd2004convex}.

Let us decompose the symmetric tensor ${\bf Y}$ into its positive and negative spectral parts:
\begin{linenomath*}
	\begin{equation}\label{app:negative_spectral_split}
		\begin{aligned}
			{\bf Y}&={\bf Y}_{+}+{\bf Y}_{-},
			\,\,\,{\bf Y}_{+}\succeq{\bf 0},
			\,\,\,{\bf Y}_{-}\preceq{\bf 0}.
		\end{aligned}
	\end{equation}
\end{linenomath*}
Denoting the eigenvalues of ${\bf Y}$ by $\lambda_i$, the orthogonality of the two spectral parts follows from
\begin{linenomath*}
	\begin{equation}\label{app:spectral_orthogonality}
		\begin{aligned}
			{\bf Y}_{+}:{\bf Y}_{-}
			&=\sum_{i=1}^{3}\max\left(\lambda_i,0\right)\min\left(\lambda_i,0\right)=0.
		\end{aligned}
	\end{equation}
\end{linenomath*}
Furthermore, for any symmetric negative semidefinite tensor ${\bf Z}$, we have
\begin{linenomath*}
	\begin{equation}\label{app:spectral_trace_sign}
		\begin{aligned}
			{\bf v}^{T}{\bf Y}_{+}^{1/2}{\bf Z}{\bf Y}_{+}^{1/2}{\bf v}
			&=\left({\bf Y}_{+}^{1/2}{\bf v}\right)^{T}{\bf Z}\left({\bf Y}_{+}^{1/2}{\bf v}\right)\leq 0
			\,\,\,\forall{\bf v}\in\mathbb{R}^{3},\\
			{\bf Y}_{+}^{1/2}{\bf Z}{\bf Y}_{+}^{1/2}
			&\preceq{\bf 0},\\
			{\bf Y}_{+}:{\bf Z}
			&=\mathrm{tr}\left({\bf Y}_{+}^{1/2}{\bf Z}{\bf Y}_{+}^{1/2}\right)\leq0.
		\end{aligned}
	\end{equation}
\end{linenomath*}

Using these properties, we establish the following representation of $\|{\bf Y}_{-}\|_F^2$
\begin{linenomath*}
	\begin{equation}\label{app:negative_spectral}
		\begin{aligned}
			\|{\bf Y}_{-}\|_F^2
			=\max_{{\bf Z}\preceq{\bf0}}\left(2{\bf Y}:{\bf Z}-\|{\bf Z}\|_F^2\right).
		\end{aligned}
	\end{equation}
\end{linenomath*}
To prove this representation, we first obtain an upper bound for the expression being maximized:
\begin{linenomath*}
	\begin{equation}\label{app:spectral_upper_bound}
		\begin{aligned}
			2{\bf Y}:{\bf Z}-\|{\bf Z}\|_F^2
			&=2{\bf Y}_{+}:{\bf Z}+2{\bf Y}_{-}:{\bf Z}-\|{\bf Z}\|_F^2\\
			&\leq2{\bf Y}_{-}:{\bf Z}-\|{\bf Z}\|_F^2\\
			&=\|{\bf Y}_{-}\|_F^2-\|{\bf Z}-{\bf Y}_{-}\|_F^2\\
			&\leq\|{\bf Y}_{-}\|_F^2.
		\end{aligned}
	\end{equation}
\end{linenomath*}
Since ${\bf Y}_{-}\preceq{\bf 0}$, the choice ${\bf Z}={\bf Y}_{-}$ is admissible and attains the upper bound:
\begin{linenomath*}
	\begin{equation}\label{app:spectral_attainment}
		\begin{aligned}
			2{\bf Y}:{\bf Y}_{-}-\|{\bf Y}_{-}\|_F^2
			&=\|{\bf Y}_{-}\|_F^2.
		\end{aligned}
	\end{equation}
\end{linenomath*}
This proves \eqref{app:negative_spectral}, with ${\bf Z}={\bf Y}_{-}$ as the unique maximizer. Since the expression being maximized is affine in ${\bf Y}$ for every fixed ${\bf Z}$, its pointwise maximum is convex. Consequently, $\|{\bf Y}_{-}\|_F^2$ is convex with respect to ${\bf Y}$. Since $\|{\bf Y}_{-}\|_F\leq\|{\bf Y}\|_F$, the maximization can be restricted to a compact set on any bounded neighborhood of ${\bf Y}$. For fixed ${\bf A}\succeq{\bf0}$, the map ${\bf y}\mapsto{\bf A}^{1/2}{\bf y}{\bf A}^{1/2}$ is linear, so the spectral terms are convex in ${\bf y}$.

Applying Danskin's theorem \cite{danskin1966maxmin} to the right-hand side of \eqref{app:negative_spectral} gives $\partial\|{\bf Y}_{-}\|_F^2/\partial{\bf Y}=2{\bf Y}_{-}$. The gradient is continuous because ${\bf Y}_{-}$ is the Frobenius projection of ${\bf Y}$ onto the negative semidefinite cone. By the chain rule, the derivative of the spectral term with respect to ${\bf y}$ is
\begin{linenomath*}
\begin{equation}\label{app:modified_gradients}
\begin{aligned}
\frac{\partial}{\partial{\bf y}}
\|\left({\bf A}^{1/2}{\bf y}{\bf A}^{1/2}\right)_{-}\|_F^2
&=2{\bf A}^{1/2}\left({\bf A}^{1/2}{\bf y}{\bf A}^{1/2}\right)_{-}{\bf A}^{1/2}\preceq{\bf0}.
\end{aligned}
\end{equation}
\end{linenomath*}

For the trace terms, $s\mapsto\langle s\rangle_+^2$ is convex because its derivative $2\langle s\rangle_+$ is non-decreasing. Since $s=-\mathrm{tr}\left({\bf yA}\right)$ is linear in ${\bf y}$ for fixed ${\bf A}$, the trace terms are convex in ${\bf y}$. Differentiation gives
\begin{linenomath*}
\begin{equation}\label{app:trace_gradients}
\begin{aligned}
\frac{\partial}{\partial{\bf y}}\langle-\mathrm{tr}\left({\bf yA}\right)\rangle_+^2
&=-2\langle-\mathrm{tr}\left({\bf yA}\right)\rangle_+{\bf A}\preceq{\bf0}.
\end{aligned}
\end{equation}
\end{linenomath*}
Taking ${\bf A}={\bf I},{\bf D},\hat{\bf D}$ for the spectral terms and ${\bf A}={\bf I},{\bf D},{\bf D}^2$ for the trace terms covers all six modified invariants in \eqref{ND8-modified}. They are continuously differentiable, although their second derivatives need not exist at switching points.

Convexity and  monotonicity of each PICNN preserve convexity when composed with these inputs. The chain rule expresses its force gradient as a sum of the negative semidefinite input gradients weighted by non-negative partial derivatives. Since $\det\left({\bf D}\right)>0$, the prefactor in \eqref{DD11} preserves both properties. All input gradients vanish at zero force. The force-independent subtraction in \eqref{DD12} then gives
\begin{linenomath*}
\begin{equation}\label{app:flow_guarantees}
\begin{aligned}
g\left(\cdot,{\bf D}\right)\text{ convex},\,\,\,
g\left({\bf0},{\bf D}\right)=0,\,\,\,
\nabla_{\bf y}g\left({\bf0},{\bf D}\right)={\bf0},\,\,\,
\nabla_{\bf y}g\left({\bf y},{\bf D}\right)\preceq{\bf0}.
\end{aligned}
\end{equation}
\end{linenomath*}
If ${\bf D}{\bf n}={\bf 0}$ for a nonzero ${\bf n}$, then $\det\left({\bf D}\right)=0$ and $\hat{\bf D}={\bf D}$. The force gradient of the determinant-weighted branch therefore vanishes, while the mixed-invariant gradients in \eqref{app:modified_gradients} and \eqref{app:trace_gradients} map ${\bf n}$ to ${\bf 0}$. Thus $\left(\nabla_{\bf y}g\right){\bf n}={\bf 0}$, which gives \eqref{D9}.

\section{Projection of the latent integrity increment}\label{app:latent_span}
According to the constitutive framework presented in Section \ref{damage_evol}, the integrity increment is proportional to the gradient of the damage flow potential with respect to the thermodynamic force. By the chain rule, this gradient belongs to the span of the gradients of the modified invariants in \eqref{ND8-modified}, defined as
\begin{linenomath*}
\begin{equation}\label{app:latent_modified_span_definition}
\begin{aligned}
\widehat{\mathcal S}\left({\bf y},{\bf D}\right)
=\underset{a=4,5,7,8,9,10}{\operatorname{span}}\left(
\frac{\partial\widehat I_a^g}{\partial{\bf y}}
\right).
\end{aligned}
\end{equation}
\end{linenomath*}

During Helmholtz free energy training, the thermodynamic force depends on the energy being identified, and some or all of the modified invariant gradients may vanish depending on the force state. In particular, all these gradients vanish for a positive semidefinite thermodynamic force. To avoid this sign-dependent degeneracy during the initial training stage, we consider the gradients of the corresponding original invariants in \eqref{ND8}, which generate the span
\begin{linenomath*}
\begin{equation}\label{app:latent_original_span}
\begin{aligned}
\mathcal S\left({\bf y},{\bf D}\right)
&=\underset{a=4,5,7,8,9,10}{\operatorname{span}}\left(
\frac{\partial I_a^g}{\partial{\bf y}}
\right)\\
&=\operatorname{span}\left(
{\bf I},{\bf y},{\bf D},{\bf D}^2,
{\bf y}{\bf D}+{\bf D}{\bf y},{\bf D}{\bf y}{\bf D}
\right).
\end{aligned}
\end{equation}
\end{linenomath*}

For a nonzero negative semidefinite thermodynamic force and a positive definite integrity tensor, \eqref{app:latent_modified_span_definition} reduces to
\begin{linenomath*}
\begin{equation}\label{app:latent_modified_span}
\begin{aligned}
\widehat{\mathcal S}\left({\bf y},{\bf D}\right)
=\operatorname{span}\left(
{\bf I},{\bf y},{\bf D},{\bf D}^2,
\hat{\bf D}{\bf y}\hat{\bf D},{\bf D}{\bf y}{\bf D}
\right),
\end{aligned}
\end{equation}
\end{linenomath*}
Expanding $\hat{\bf D}{\bf y}\hat{\bf D}$ using the definition of $\hat{\bf D}$ following \eqref{ND8-modified} gives
\begin{linenomath*}
\begin{equation}\label{app:latent_expanded_tensor}
\begin{aligned}
\hat{\bf D}{\bf y}\hat{\bf D}
&={\bf D}{\bf y}{\bf D}+\det\left({\bf D}\right)\left({\bf y}{\bf D}+{\bf D}{\bf y}\right)+\det\left({\bf D}\right)^2{\bf y}.
\end{aligned}
\end{equation}
\end{linenomath*}
Since $\det\left({\bf D}\right)>0$, it follows that
\begin{linenomath*}
\begin{equation}\label{app:latent_span_equivalence}
\begin{aligned}
\widehat{\mathcal S}=\mathcal S,
\,\,\, {\bf y}\preceq{\bf 0},
\,\,\, {\bf y}\ne{\bf 0},
\,\,\, {\bf D}\succ{\bf 0}.
\end{aligned}
\end{equation}
\end{linenomath*}
The spans can differ for general thermodynamic forces. The equivalence in \eqref{app:latent_span_equivalence} motivates using the original invariant gradients to regularize latent integrity evolution during energy training, while the parameterization in \eqref{TR1-state} independently ensures irreversibility.

For an active update, we therefore define
\begin{linenomath*}
\begin{equation}\label{TR4}
\begin{aligned}
\Delta{\bf D}_{n+1}^{E}
&={\bf D}_{n+1}^{E}-{\bf D}_n^{E},\\
\mathcal S_{n+1}
&=\mathcal S\left({\bf y}_{n+1}^{E,\mathrm{tr}},{\bf D}_n^{E}\right).
\end{aligned}
\end{equation}
\end{linenomath*}
With $\mathcal A^E$ denoting the set of active update indices, the span loss takes the form 
\begin{linenomath*}
\begin{equation}\label{TR5}
\begin{aligned}
\mathcal L_{\rm sp}
=\sum_{n\in\mathcal A^E}
\frac{
\left\|
\Delta{\bf D}_{n+1}^{E}
-\Pi_{\mathcal S_{n+1}}\left(\Delta{\bf D}_{n+1}^{E}\right)
\right\|_F^2}
{\left\|\Delta{\bf D}_{n+1}^{E}\right\|_F^2},
\end{aligned}
\end{equation}
\end{linenomath*}
where $\Pi_{\mathcal S_{n+1}}$ denotes the least-squares approximation in $\mathcal S_{n+1}$ with ridge regularization \cite{hoerl1970ridge}.

\section{Explicit linearized update}\label{approx_update}
The consistency equation is linearized about the trial state obtained at the prescribed deformation, with the integrity tensor and damage threshold known from the previous increment. The corresponding damage-conjugate force and value of the loading function are given by
\begin{linenomath*}
\begin{equation}\label{DD14}
\begin{aligned}
{\bf y}_{n+1}^{\mathrm{tr}}
&={\bf y}\left({\bf C}_{n+1},{\bf D}_n\right),\\
f_{n+1}^{\mathrm{tr}}
&=f\left({\bf y}_{n+1}^{\mathrm{tr}},r_n\right).
\end{aligned}
\end{equation}
\end{linenomath*}
For $f_{n+1}^{\mathrm{tr}}\leq0$, the integrity and threshold are set to their previous values, i.e., ${\bf D}_{n+1}={\bf D}_n$ and $r_{n+1}=r_n$. For $f_{n+1}^{\mathrm{tr}}>0$, the flow direction is held fixed at its trial value, and the integrity tensor is written as a function of the multiplier increment $\Delta\gamma$
\begin{linenomath*}
\begin{equation}\label{DD15}
\begin{aligned}
{\bf D}_{n+1}\left(\Delta\gamma\right)
&={\bf D}_n+\Delta\gamma
\frac{\partial g}{\partial{\bf y}}
\left({\bf y}_{n+1}^{\mathrm{tr}},{\bf D}_n\right).
\end{aligned}
\end{equation}
\end{linenomath*}
Now, the consistency residual and its derivative at the trial state can be represented as
\begin{linenomath*}
\begin{equation}\label{DD16}
\begin{aligned}
R_{n+1}\left(\Delta\gamma\right)
&=f\left({\bf y}\left({\bf C}_{n+1},{\bf D}_{n+1}\left(\Delta\gamma\right)\right),r_n+\Delta\gamma\right),\\
R_{n+1}\left(0\right)&=f_{n+1}^{\mathrm{tr}},\\
R_{n+1}'\left(0\right)
&=
\frac{\partial f}{\partial{\bf y}}
\left({\bf y}_{n+1}^{\mathrm{tr}},r_n\right)
:
\left(
\frac{\partial{\bf y}}{\partial{\bf D}}
\left({\bf C}_{n+1},{\bf D}_n\right)
:
\frac{\partial g}{\partial{\bf y}}
\left({\bf y}_{n+1}^{\mathrm{tr}},{\bf D}_n\right)
\right)-1.
\end{aligned}
\end{equation}
\end{linenomath*}
Now, linearizing $R_{n+1}\left(\Delta\gamma\right)=0$ about $\Delta\gamma=0$ gives
\begin{linenomath*}
\begin{equation}\label{DD16-1}
\begin{aligned}
\Delta\gamma_{n+1}^{\mathrm{lin}}
=-\frac{f_{n+1}^{\mathrm{tr}}}{R_{n+1}'\left(0\right)},
\end{aligned}
\end{equation}
\end{linenomath*}
with the following update
\begin{linenomath*}
\begin{equation}\label{DD17}
\begin{aligned}
{\bf D}_{n+1}
&={\bf D}_n+\Delta\gamma_{n+1}^{\mathrm{lin}}
\frac{\partial g}{\partial{\bf y}}
\left({\bf y}_{n+1}^{\mathrm{tr}},{\bf D}_n\right),\\
r_{n+1}&=r_n+\Delta\gamma_{n+1}^{\mathrm{lin}}.
\end{aligned}
\end{equation}
\end{linenomath*}

For an active increment, it is noted that the consistency denominator must remain positive to ensure $\Delta\gamma_{n+1}^{\mathrm{lin}}>0$
\begin{linenomath*}
\begin{equation}\label{DD18}
\begin{aligned}
-R_{n+1}'\left(0\right)>0.
\end{aligned}
\end{equation}
\end{linenomath*}
During training, the penalty in \eqref{TR9} applies to active increments for which the denominator falls below $\delta_{\min}$.

\section*{Declarations}
The authors have no conflicts of interest to declare. 
\section*{Acknowledgments}
The authors gratefully acknowledge support from the U.S. Army Research Office under Award W911NF-24-1-0244.
\bibliography{References}

\end{document}